\documentclass[prd,10pt,twocolumn,nofootinbib,aps,preprintnumbers,superscriptaddress]{revtex4-2}

\usepackage{amsmath,amssymb,amsfonts,amsthm}
\usepackage{mathtools}
\usepackage{bm}
\usepackage{graphicx}
\usepackage[caption=false]{subfig}
\usepackage[dvipsnames,table]{xcolor}
\usepackage{hyperref}

\usepackage[utf8]{inputenc}

\usepackage{verbatim}
\usepackage[T1]{fontenc}

\newcommand{\pa}[1]{\left(#1\right)}

\hypersetup{urlcolor=BlueViolet,
             citecolor=WildStrawberry,
             linkcolor=PineGreen, 
             colorlinks=true}

\def\beq{\begin{equation}}
\def\eeq{\end{equation}}
\def\be{\begin{equation}}
\def\ee{\end{equation}}
\def\barr{\begin{array}{lr}}
\def\earr{\end{array}}
\def\bea{\begin{eqnarray}}
\def\eea{\end{eqnarray}}

\def\S{{\cal S}}

\def\a{\alpha}

\def\d{\delta}

\def\f{\phi}

\def\m{\mu}

\def\p{\pi}

\def\F{\Phi}
\def\G{\Gamma}

\def\S{\Sigma}

\def\BHi{{\rm BH_i}}
\def\BHf{{\rm BH_f}}

\usepackage{booktabs}

\begin{document}

\title{New forecasts for ultra-light superradiant clouds\\ from atomic interferometers, LISA and 3G gravitational wave detectors}

\author{Diego Blas}
\affiliation{\it Institut de F\'{i}sica d'Altes Energies (IFAE), The Barcelona Institute of Science and Technology, Campus UAB, 08193 Bellaterra (Barcelona), Spain \vskip 3pt
}
 
\affiliation{{\it Instituci\'o Catalana de Recerca i Estudis Avan\c{c}ats (ICREA),
Passeig Llu\'is Companys 23, 08010 Barcelona, Spain}%\\ dblas@ifae.es 
\vskip 3pt}

 \author{Dhruv-Pathak Govardhan}
 \affiliation{Theoretical Particle Physics and Cosmology Group, Department of Physics, King's College London, UK}
 
\author{Christopher McCabe}%
\affiliation{Theoretical Particle Physics and Cosmology Group, Department of Physics, King's College London, UK}

\begin{abstract}
Ultralight scalar and vector bosons can form superradiant clouds
around spinning black holes, producing gravitational waves that
probe their existence independently of their dark-matter abundance.
We present the first unified population study
of both stochastic and individually resolvable signals from these
fields across stellar-mass, intermediate-mass and supermassive
black holes.
A central new ingredient is an intermediate-mass black-hole
(IMBH) population formed through runaway stellar collisions in
dense clusters, with formation probabilities and remnant masses
calibrated to numerical simulations.
Following cloud growth and GW depletion, we construct
peak-integrated sensitivity curves and resolvable-source forecasts
for two atomic interferometer proposals (AI-km and AEDGE), LISA, 
LIGO--Virgo--KAGRA and a third-generation benchmark for ground-based laser interferometers, spanning boson masses
$m_b\sim10^{-17}$--$10^{-12}\,\mathrm{eV}/c^2$.
For our central population model, IMBH clouds produce a detectable
vector background in the decihertz band, where the scalar
background is less accessible, and dominate third-generation
resolvable-source forecasts at boson masses of a few
$10^{-14}\,\mathrm{eV}/c^2$.
Ideal coherent LISA and AEDGE forecasts reach order $10^4$ clouds
above the isolated-source sensitivity threshold for both fields.
Complementary distance-reach maps across black-hole mass and spin characterize individual-source sensitivity for newly saturated clouds, supplemented by illustrative age-dependent SNR benchmarks
for the proposed IMBH in $\omega$ Centauri.
Our results establish the importance of IMBH populations and of atomic interferometers in connecting superradiance searches across gravitational-wave
frequency bands and linking ultralight-particle physics to
black-hole formation.
\end{abstract}

\maketitle

%%%%%%%%%%%%%%%%%%%%%%%%%%%%%%%%%%%%%%%%%%%%%
\section{\label{introduction}Introduction}
%%%%%%%%%%%%%%%%%%%%%%%%%%%%%%%%%%%%%%%%%%%%%

Despite the compelling gravitational evidence for dark matter, its microscopic identity remains unknown \cite{Planck2018,Bertone:2018krk}. Ultralight bosons, including axions and axion-like particles, are especially well-motivated candidates for ultralight dark matter (ULDM) \cite{Ferreira:2020fam}, yet their feeble nongravitational couplings can make conventional searches difficult. 

\begin{figure*}[t]
    \centering
    \includegraphics[width=\textwidth]{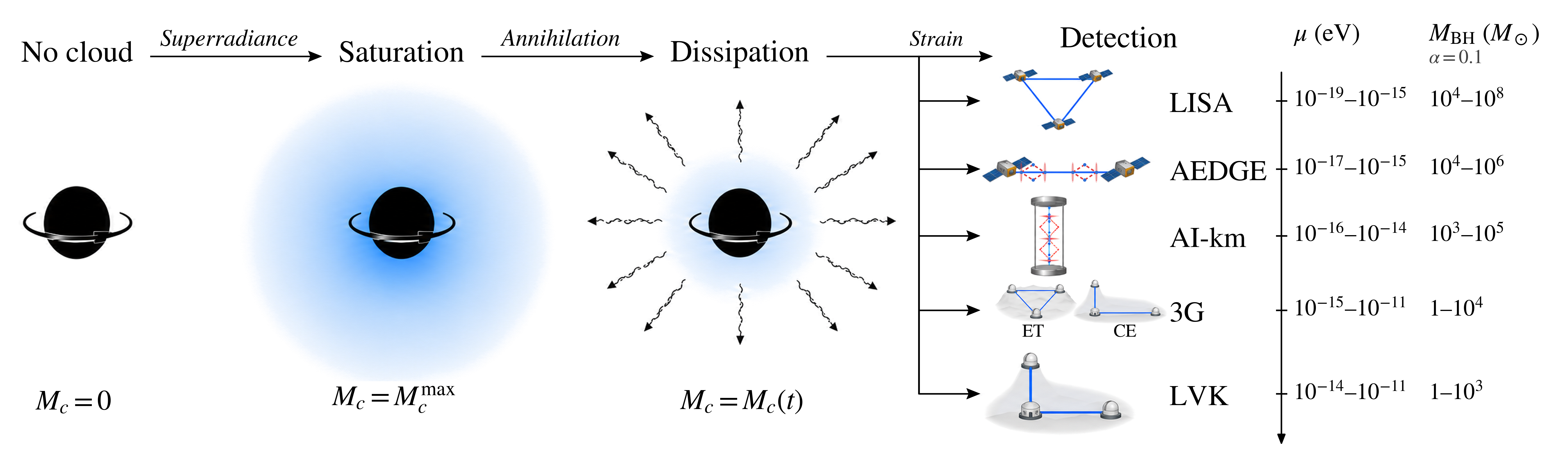}
    \caption{Superradiant growth, saturation, and subsequent
    dissipation of a boson cloud through gravitational-wave
    emission, with detection prospects across AI-km, AEDGE,
    LISA, third-generation (3G) detectors, and LVK. }
    \label{fig:superradiance_schematic}
\end{figure*}

Black-hole superradiance offers a qualitatively different route to confirm or rule out these candidates: it can amplify a bosonic field of mass $m_{b}$ through gravity alone, while the resulting cloud can be observed through the gravitational waves (GWs) that it emits, or related effects in the dynamics of the seed black hole~\cite{Arvanitaki:2010sy,Brito:2015oca}. Since the emitted GWs have frequency $f\approx m_b c^2/(\pi\hbar)$,  (see Eq.~\eqref{eq:SRfreq}; $c$ is the speed of light in vacuum; $\hbar$ is the reduced Planck's constant), a coverage of the different masses requires exploring GWs in the broader possible band. Furthermore, this phenomenon necessitates a highly spinning black hole with mass satisfying $M_{\rm BH}\sim {\cal O}(0.1)(c\hbar)/ (G m_b)$ (cf. Eq.~\eqref{eq:alpha} below; $G$ is Newton's gravitational constant), and the current and future bounds rely on studies of populations of black holes of different masses.   The process is summarized in Fig.~\ref{fig:superradiance_schematic}.

Previous work has concentrated on two frequency bands and certain astrophysical BH populations that leave signals therein. At the high frequency end\footnote{BHs formed by channels beyond the standard model may also be used for higher masses (frequencies), though in this case both the existence of the ultra-light boson and the existence of this family of BHs are tested simultaneously, see e.g. \cite{Aggarwal:2025noe}.}, in the LIGO-Virgo-KAGRA (LVK) band, the first population calculations predicted stochastic and resolvable signals from clouds around stellar-mass black holes~\cite{BritoEtAl2017PRL,Brito:2017zvb}; recent work has substantially refined the population systematics of this channel \cite{Ellis:2026gwt}. These predictions have been confronted directly with data. The first scalar-SGWB search found no signal in LVK O1 and, although it could not set a population-robust mass bound, excluded $\mu=m_b c^2$ in the band $2.0\times10^{-13}\,\mathrm{eV}\leq\mu\leq3.8\times10^{-13}\,\mathrm{eV}$ under optimistic assumptions~\cite{TsukadaEtAl2019}. An analysis of O1--O3 data subsequently reported $1.5\times10^{-13}\,\mathrm{eV}\leq\mu\leq1.5\times10^{-12}\,\mathrm{eV}$ excluded at $95\%$ credibility for a uniform isolated-black-hole spin distribution on $[0,1]$, with the endpoints shifting under alternative spin priors~\cite{YuanJiangHuang2022}. Complementary all-sky and directed continuous-wave searches have found no cloud signal and have set source-dependent exclusion regions \cite{PalombaEtAl2019,SunBritoIsi2020,LVK2022BosonClouds}. Spin-population analyses have likewise disfavored the range $1.3\times10^{-13}$--$2.7\times10^{-13}\,\mathrm{eV}$ using GWTC-2 \cite{NgEtAl2021}. An independent analysis of GWTC-5 has since reported a broader $1.7\times10^{-14}$--$3.3\times10^{-12}\,\mathrm{eV}$ exclusion at $95\%$ confidence \cite{Ning:2026ebu}; most recently, LVK O4b/c observations excluded the interval $1.39\times10^{-13}$--$6.94\times10^{-13}\,\mathrm{eV}$ for scalars at $90\%$ confidence \cite{LIGOScientific:2026hex}. Including earlier high-spin events extends the union of published $90\%$-level exclusions to approximately $5.5\times10^{-14}\lesssim\mu/{\rm eV}\lesssim2.6\times10^{-12}$ for scalars and $1.1\times10^{-14}\lesssim\mu/{\rm eV}\lesssim5.3\times10^{-12}$ for vectors, assuming an available superradiant spin-down time
of at least $10^5\,{\rm yr}$ \cite{Aswathi:2025nxa,LIGOScientific:2025brd}.

At lower frequencies, population studies forecast an SGWB and resolvable sources for LISA, while LISA measurements of massive-black-hole spins and post-merger follow-ups have been proposed as complementary probes for the range $5\times10^{-19}\,\rm eV\lesssim\mu \lesssim 5\times 10^{-16}\,eV$ \cite{BritoEtAl2017PRL,Brito:2017zvb,GiannakoudiEtAl2026}. Since LISA will not provide observational bounds in the near future, present constraints at these masses instead rely mainly on electromagnetic spin estimates of supermassive black holes and inherit the associated accretion and spin-modeling systematics \cite{CardosoEtAl2018,StottMarsh2018,HoofEtAl2025}. 

Crucially, existing spin compilations already identify the absence of intermediate-mass black holes (IMBH) measurements as the reason that the stellar and supermassive exclusion regions do not meet \cite{StottMarsh2018}. The observational program therefore leaves an intermediate black-hole and boson-mass regime only sparsely tested (see, e.g., \cite{Wen:2021yhz}), whose main band resides in the decihertz range, but that may have implications also for LVK and LISA searches, as we will show.

Atom interferometers are designed precisely for the corresponding midband, from roughly $10^{-2}\,\mathrm{Hz}$ to a few hertz, corresponding to $10^{-17}\,\mathrm{eV}\lesssim\mu\lesssim10^{-14}\,\mathrm{eV}$, filling this gap between LVK and LISA, and their science cases already emphasize both fundamental physics and IMBH binaries \cite{Badurina:2020qhz,AEDGE:2019nxb,LargeScaleAI2023} (see~\cite{Sharma:2026tff} and references therein for other proposals to cover this band in the future). As a result, they are expected to be key to detecting, or, in the absence of a signal, constraining scalar ULDM candidates through the collective GW emission of superradiant black holes. This direction was hindered by the lack of a population-level prediction for GWs from superradiant clouds around IMBHs. We here supply this missing link, rather than extrapolating a stellar- or supermassive-black-hole mass function into the intermediate regime, and derive the corresponding results for ULDM. 
Motivated by the fast-runaway channel, we model IMBH formation in dense, young, metal-poor star clusters, where repeated stellar collisions assemble a very massive star that subsequently collapses to an IMBH \cite{GreeneStraderHo2020,Rantala:2024crf}. The cosmic population is constructed from the cluster formation-rate density $C(z)=\Gamma(z)\psi(z)$, the initial cluster mass function $\Phi(M_{\rm cl})$, and a formation efficiency $f_{\rm IMBH}(\Sigma_h,\zeta_\star)$ calibrated to the density- and metallicity-dependent cluster simulations of Ref.~\cite{Rantala2026}.

Combining the IMBH population with the stellar-mass and supermassive populations yields the first superradiant SGWB calculation (full spectrum $\Omega_{\rm GW}(f)$) with separately modeled contributions from all three black-hole mass scales, and the first dedicated forecast of the IMBH-cloud background for atom interferometers. Indeed, we present bounds for $10^{-17}\,\mathrm{eV}\leq\mu\leq10^{-14}\,\mathrm{eV}$ to display the transition between black-hole populations, using estimates for LISA, 3G detectors \cite{LIGOScientific:2016wof,Yuan:2021ebu,Hild:2010id,Branchesi:2023mws}, terrestrial km-scale atomic interferometers and space-based concepts for atomic interferometers. We compare the predicted spectra with shape-matched \textit{peak-integrated} sensitivity curves \cite{Schmitz:2020syl} rather than relying on a pointwise crossing or on power-law templates \cite{Thrane:2013oya,Schmitz:2020syl}. The result is a conditional discovery-or-exclusion forecast: a signal would probe a mass range not targeted by existing LVK searches, and also contribute further sources for masses where stellar populations have been scrutinized, whereas a null result would constrain those ranges jointly with the assumed IMBH abundance and spin distribution, rather than furnishing a population-independent axion bound. 

The remainder of the paper follows this causal chain from microscopic dynamics to an experimental inference. Section~\ref{bg} reviews cloud growth, saturation, and GW dissipation and fixes the single-source spectrum used throughout. Section~\ref{signal} promotes that source to a cosmological population, treating stellar-mass, intermediate-mass, and supermassive black holes in turn and deriving the corresponding components of $\Omega_{\rm GW}$. Section~\ref{pisc} then constructs the peak-integrated sensitivity curves and bands, and presents the reach of our considered detectors. Section~\ref{sec:individual} presents the expected numbers of
individually resolvable clouds and maps their detection reach
across black-hole mass and spin, with $\omega$~Centauri as a nearby reference target. Section~\ref{discuss} closes by assessing the dominant astrophysical and detector uncertainties and by stating the conditions under which a detection or exclusion can be interpreted as evidence for, or a bound on, an ultralight scalar or vector. Finally, the appendices are dedicated to more technical discussions.

%%%%%%%%%%%%%%%%%%%%%%%%%%%%%%%%%%%%%%%%%%%%%
\section{\label{bg}Black hole superradiance and gravitational wave emission}
%%%%%%%%%%%%%%%%%%%%%%%%%%%%%%%%%%%%%%%%%%%%%

In this section, we review the theory of cloud formation and dissipation. The main objects of interest are the stochastic gravitational wave background and the characteristic strain of an individual source. Accounting explicitly for the time elapsed between BH formation and GW emission, the first is given by~\cite{Phinney:2001di,Ellis:2026gwt}

\begin{equation}
\begin{aligned}\label{sgwb}
\Omega_{\mathrm{GW}}(f)
={}&
\frac{f}{\rho_c c^2}
\int d\chi\,dM_{\mathrm{BH}}\,dz\,
\frac{dt_L}{dz}
\\
&\times
\int_0^{t(z)}dt_{\mathrm{form}}\,
\frac{d^2\dot n}{dM_{\mathrm{BH}}\,d\chi}
(M_{\mathrm{BH}},\chi,t_{\mathrm{form}})
\\
&\times
\frac{dP_s}{d f_s}
\left(f_s,\,t(z)-t_{\mathrm{form}};\,M_{\mathrm{BH}},\chi\right),
\end{aligned}
\end{equation}
where \(\rho_c=3H_0^2/(8\pi G)\) is the critical mass density, \(f\) is the detector-frame frequency, and \(f_s=f(1+z)\) is the source-frame frequency at emission redshift \(z\). Here, \(t(z)=t_0-t_L(z)\) is cosmic time, \(t_0\) is the present age of the Universe, and \(t_{\mathrm{form}}\) is the BH formation time. The lookback time is
\begin{equation}
t_L(z)=\frac{1}{H_0}\int_0^z
\frac{dz'}
{(1+z')\sqrt{\Omega_m(1+z')^3+\Omega_\Lambda}},\label{lookback}
\end{equation}
where we neglect radiation and set \(\Omega_\Lambda=0.7\) and \(\Omega_m=0.3\). The quantity \(d^2\dot n/(dM_{\mathrm{BH}}\,d\chi)\) is the BH formation rate per comoving volume, source-frame time, initial mass \(M_{\mathrm{BH}}\), and dimensionless spin \(\chi\). The spectral power \(dP_s/df_s\) is evaluated at BH age \(t(z)-t_{\mathrm{form}}\) and vanishes before cloud saturation. 
 
We assume isotropy and homogeneity for the extragalactic BH distribution. Galactic BHs are expected to contribute subdominantly to the SGWB but might contribute significantly to resolvable events, which we do not consider.  We review the population models in the population section.

%%%%%%%%%%%%%%%%%%%%%%%%%%%%%%%%%%%%%%%%%%%%%
\subsection{Cloud Formation}
%%%%%%%%%%%%%%%%%%%%%%%%%%%%%%%%%%%%%%%%%%%%%

We consider a Kerr black hole with initial mass $M_\BHi$, angular momentum $J_i$, and dimensionless spin 
\begin{equation}
    \chi_i = \frac{c J_i}{G M_\BHi^2}.
\end{equation}
If a scalar ULDM bosonic field with rest mass $m_b$ is present that satisfies the superradiant instability \cite{Brito:2015oca}
\begin{equation} \label{supinst}
    0<\omega_R<m \Omega_H, \quad \Omega_H = \frac{c^3}{G M_\BHi} \frac{\chi_i}{2(1 + \sqrt{1 - \chi_i^2})},
\end{equation}
any field fluctuation in this mode will grow and form a bound system with the black hole (superradiance) \cite{Brito:2015oca,Arvanitaki:2014wva}. In the previous expression, a given mode will be denoted with its quantum numbers $nlm$, $m$ being the azimuthal number, and $\omega_R$ is the real part of the bound state angular frequency.  A key quantity here is the gravitational ``fine structure'' constant $\alpha$, which is the ratio of the gravitational radius of the black hole to the reduced Compton wavelength of the boson, given by (recall $\mu=m_bc^2$)
\begin{equation}
\label{eq:alpha}
    \alpha = \frac{G M_\BHi \mu}{\hbar c^3} \approx 7.48 \times 10^{-2} \left(\frac{\mu}{10^{-14}\ \mathrm{eV}} \right) \left(\frac{M_\BHi}{10^3\ M_\odot} \right),
\end{equation}
with $M_\odot$ being the Solar mass.
This parameter $\alpha$ couples the particle physics scale to the black hole scale, as observationally relevant signals appear when $\alpha \sim \mathcal{O}(0.1)$~\cite{Arvanitaki:2010sy}. For small $\alpha$, for a mode of quantum number $n$ one finds
\begin{equation}
\label{eq:omegaR}
    \omega_R \approx \frac{\mu}{\hbar} \left( 1 - \frac{\alpha^2}{2 n^2}\right),
\end{equation}
From Eq.~\eqref{supinst}, the minimum spin required for superradiance to happen is 
\begin{equation}
    \chi_{min} = \frac{4 x}{1 + 4 x^2}, \quad x = \frac{G M_\BHi\omega_R}{m c^3}, \quad 0<x<\frac{1}{2}.
\end{equation}
In the $\alpha \ll 1$ regime, $x \approx \frac{\alpha}{m}$, this is equivalent to asking that
\begin{equation} \label{eq:supalphacond}
    \a < \a_{\mathrm{crit}} = \frac{m \chi_i}{2(1 + \sqrt{1-\chi_i^2})} .
\end{equation}
Once superradiance begins, the ULDM cloud grows by extracting
energy and angular momentum from the Kerr black hole. Growth
of a given mode saturates when Eq.~\eqref{supinst} becomes an
equality. Higher-$m$ modes may subsequently extract further spin
if they remain superradiantly unstable and grow within the
available time~\cite{Yuan:2021ebu}.

Neglecting radiative losses during growth and taking
$\omega_R\simeq\mu/\hbar$, energy and angular-momentum conservation
give the black-hole mass at saturation of the selected mode
as~\cite{Yuan:2021ebu,Brito:2017zvb}
\begin{equation}
\label{mfinal}
    \frac{M_\BHf}{M_\BHi}
    =
    \frac{2m^2(m-\alpha\chi_i)}
    {m^3+\sqrt{m^6-16m^2\alpha^2(m-\alpha\chi_i)^2}},
\end{equation}
where $\alpha$ is evaluated using the initial black-hole mass.
The final angular momentum is
$J_f=J_i-(m/\omega_R)(M_\BHi-M_\BHf)c^2$, and the cloud mass
at saturation is ${\cal M}_c\simeq M_\BHi-M_\BHf$.

This mass sets the energy reservoir available for subsequent
GW emission and corresponds to a saturation occupation number
$N_{\rm sat}^{nlm}\simeq{\cal M}_c c^2/(\hbar\omega_R)$.
To determine when this reservoir is established, we follow the
growth from an initial occupation number $N_{\rm seed}^{nlm}$.
During the linear regime, treating the growth rate as constant,
\begin{equation}
    N^{nlm}(t)\simeq N_{\rm seed}^{nlm}
    \exp\left(\frac{t}{\tau_{\rm inst}^{nlm}}\right),
    \qquad
    \tau_{\rm inst}^{nlm}=\frac{1}{2\omega_I}.
\end{equation}
Here $\omega_I>0$ is the imaginary part of the quasi-bound-state
frequency~\cite{Baryakhtar:2020gao}. The factor of two arises
because the occupation number scales with the squared field
amplitude. Thus $\tau_{\rm inst}^{nlm}$ is the occupation-number
e-folding time; reaching saturation requires enough e-folds to
grow from $N_{\rm seed}^{nlm}$ to $N_{\rm sat}^{nlm}$.

For the dominant scalar 211 level \cite{Baryakhtar:2020gao},
\begin{equation}
\tau^{211}_{\mathrm{inst}}
\approx
3.75\mathrm{yr}\,
\left(\frac{M_\BHi}{10^3\,M_{\odot}}\right)
\left(\frac{0.1}{\alpha}\right)^{9}
\left(
\frac{1}{\chi_i} \right),\
\label{eq:tau211}
\end{equation}
and for the second largest mode 322, we have
\begin{equation}
\tau^{322}_{\mathrm{inst}}
\approx
2.16 \times 10^7~\mathrm{yr}\,
\left(\frac{M_\BHi}{10^3\,M_{\odot}}\right)
\left(\frac{0.1}{\alpha}\right)^{13} \left(
\frac{1}{\chi_i(1 +3\chi_i^2)}\right).\
\end{equation}
The $211$ level generally grows first, but this hierarchy alone does not ensure that higher levels are irrelevant: their subsequent growth can alter the lifetime of the $211$ cloud. Higher modes can become important in parts of parameter space, particularly towards the upper boson-mass range of stellar-black-hole calculations \cite{Yuan:2021ebu}. Our forecasts therefore describe the \(211\) contribution rather than a complete multimode evolution.

The total time required for the cloud to reach saturation for a given mode can then be given as 
\begin{equation} \label{sat time}
    t_{\rm sat}^{nlm} = N^{nlm}_{\rm efold} \tau_{\rm inst}^{nlm},
\end{equation}
where $N^{nlm}_{\rm efold}$ is the number of e-folds required to fully form the cloud~\cite{Baryakhtar:2020gao,Zhu:2020tht}
\begin{equation}
   N^{nlm}_{\rm efold} = \ln\left(
   \frac{N_{\max}^{n\ell m}}{N_{\rm seed}^{nlm}}
   \right),
\end{equation}
where 
\begin{equation}
    N_{\max}^{nlm}
\simeq
\frac{M_\BHi - M_\BHf}{m_b}.
\end{equation}
For vacuum seeding, one may take $N^{nlm}_{\rm seed} = 1$. For the 211 mode, $N^{nlm}_{\rm efold} \approx 180$ \cite{Zhu:2020tht}. To ensure that the cloud has fully formed, we require that the cloud formation time is less than the lookback time of formation of the black hole that we will use in Eq.~\eqref{sgwb}. So, we impose the condition 
\begin{equation}
    t_{\rm sat}^{nlm} < t_L(z_{\mathrm{form}}) - t_L(z),
\end{equation}
where the lookback time $t_L(z)$ is given by equation \eqref{lookback}.

%%%%%%%%%%%%%%%%%%%%%%%%%%%%%%%%%%%%%%%%%%%%%%%%%%%%%%%%%
\subsection{Cloud Dissipation}
%%%%%%%%%%%%%%%%%%%%%%%%%%%%%%%%%%%%%%%%%%%%%%%%%%%%%%%%%

After the boson cloud has grown to the superradiant saturation point, it can dissipate via different channels. The most prominent contribution comes from the annihilation channel in which two bosons in the cloud annihilate into one graviton \cite{Brito:2015oca}. Since the signal is nearly monochromatic, its source-frame spectral power can be written as 
\begin{equation}
\frac{dP_s}{df_s}(f_s,T;M_{\rm BH_i},\chi_i)
=
P_{\mathrm{GW}}\!\left(T-t_{\mathrm{sat}}^{nlm}\right)
\delta\!\left(f_s-\frac{\omega_R}{\pi}\right),
\end{equation}
where \(T=t(z)-t_{\mathrm{form}}\) is the BH age, \(f_s=f(1+z)\) is the source-frame frequency variable, and \(P_{\mathrm{GW}}(t<0)=0\). Neglecting the small binding-energy correction, the emission is concentrated at (recall Eq.~\eqref{eq:omegaR})
\begin{equation}
f_s=\frac{\omega_R}{\pi}
\approx 4.84\,\mathrm{Hz}
\left(\frac{\mu}{10^{-14}\,\mathrm{eV}}\right).
\label{eq:SRfreq}
\end{equation}

For a scalar cloud occupying a fixed $nlm$ level with $m=l$,
we write the post-saturation gravitational-wave luminosity as
\begin{equation}
P_{\mathrm{GW}}(t')
=
\frac{c^5}{G}
\left(\frac{\mathcal{M}_c(t')}{M_\BHf}\right)^2
F(\alpha_f),
\label{eq:powerflat}
\end{equation}
where $\mathcal{M}_c(t')$ is the evolving cloud mass,
$M_\BHf$ is the BH mass after saturation, and $\alpha_f$
is the gravitational coupling evaluated at $M_\BHf$.
The time $t'=T-t_{\mathrm{sat}}^{nlm}$ is measured from saturation. The dimensionless function $F$ encodes the
radiation efficiency, with its dependence on the cloud's
quantum numbers left implicit.

In the small-$\alpha_f$, flat-spacetime approximation of
\cite{Yoshino:2013ofa}, this function is
\begin{equation}
F_{\mathrm{flat}}(\alpha_f)
=
\frac{
16^{l+1}l(2l-1)\Gamma(2l-1)^2\Gamma(l+n+1)^2
}{
n^{4l+8}(l+1)\Gamma(l+1)^4
\Gamma(4l+3)\Gamma(n-l)^2
} \alpha_f^{4l+10},
\end{equation}
where $\Gamma(x)$ is the gamma function. For the $211$ level, $F_{\mathrm{flat}}(\alpha_f) = \frac{\a_f^{14}}{640}$. We instead adopt the Kerr power model
of \cite{Siemonsen:2022yyf},
implemented in \texttt{SuperRad}.
Their calculation solves the sourced Teukolsky equation
on a Kerr background and evaluates the emission at
superradiant saturation, $\omega_R=m\Omega_H$.
This condition fixes the BH spin for a given $\alpha_f$,
allowing the rescaled power to be expressed as a function
of $\alpha_f$ alone.

Our implementation uses a compact representation of the
\texttt{SuperRad} version~0.3.0 power model. For
$\alpha_f<0.2$, we retain the authors' low-coupling fit,
\begin{equation}
F_{\mathrm{Kerr}}^{211}(\alpha_f)
\approx
\alpha_f^{14}
\left(
0.011
-
0.029\,\alpha_f
\right).
\label{eq:powerKerrLowAlpha}
\end{equation}
For $0.2\leq\alpha_f\leq0.45$, we approximate their
interpolated numerical power by fitting
$\ln[F_{\mathrm{SuperRad}}^{211}(\alpha_f)/\alpha_f^{14}]$
with an eighth-degree Chebyshev expansion:
\begin{equation}
F_{\mathrm{Kerr}}^{211}(\alpha_f)
=
\alpha_f^{14}
\exp\!\left[
\sum_{k=0}^{8}c_k T_k(x)
\right],
\quad
x=\frac{\alpha_f-0.325}{0.125},
\label{eq:powerKerrFit}
\end{equation}
where $T_k$ denotes the Chebyshev polynomial of the first
kind. The fit parameters are given in Appendix \ref{ApFit}. 

Holding \(M_\BHf\) fixed during dissipation and using
\begin{equation}
P_{\mathrm{GW}}(t')
=
-\frac{d}{dt'}\left(\mathcal{M}_c(t')c^2\right),
\end{equation}
we obtain
\begin{equation}
\mathcal{M}_c(t')
=
\frac{\mathcal{M}_c^{\mathrm{max}}}
{1+t'/\tau_{\mathrm{GW}}},
\qquad
\tau_{\mathrm{GW}}
=
\frac{\mathcal{M}_c^{\mathrm{max}}c^2}
{P_{\mathrm{GW}}(0)}.
\end{equation}
Neglecting GW losses during cloud growth, the maximum cloud mass is \(\mathcal{M}_c^{\mathrm{max}}=M_\BHi-M_\BHf\). The depletion timescale for the 211 mode   reads\footnote{We find a factor of 10 difference with the formula in the similar formula of~\cite{Brito:2017zvb}, which seems to be a typo.} \cite{Brito:2017zvb}
\begin{equation}\label{eq:decaygw}
\tau_{\mathrm{GW}}^{211}
\approx
78\,\mathrm{yr}
\left(\frac{M_\BHf}{10^3M_\odot}\right)
\left(\frac{10^{-11}}{d\tilde E/dt}\right)
\left(\frac{0.2M_\BHf}{\mathcal{M}_c^{\mathrm{max}}}\right),
\end{equation}
where \(d\tilde E/dt= \frac{G}{c^5}P_{\mathrm{GW}}(M_\BHf/\mathcal{M}_c)^2\) is constant during dissipation, and the normalization factor
is related to $\alpha^{14}$ in Eq.~\eqref{eq:powerflat}.

The instantaneous power is 
\begin{equation}
P_{\mathrm{GW}}(t')
=
\frac{\mathcal{M}_c^{\mathrm{max}}c^2\tau_{\mathrm{GW}}}
{(t'+\tau_{\mathrm{GW}})^2},
\end{equation}
while the energy radiated over a source-frame duration \(\Delta t\) reads (recall that the $t'$ variable in this section is defined with the origin at the saturation time of the cloud, when it starts emitting)
\begin{equation}
E_{\mathrm{GW}}(\Delta t)
=
\int_0^{\Delta t}dt'\,P_{\mathrm{GW}}(t')
=
\mathcal{M}_c^{\mathrm{max}}c^2
\frac{\Delta t}{\Delta t+\tau_{\mathrm{GW}}}.
\end{equation}
For emission up to today,
\(\Delta t=\max\{t_L(z_{\mathrm{form}})-t_{\mathrm{sat}}^{nlm},0\}\),
the corresponding time-integrated source-frame spectrum is \cite{Phinney:2001di,Brito:2017zvb}
\begin{equation}
\frac{dE_s}{df_s}
=
E_{\mathrm{GW}}(\Delta t)
\delta\!\left(f_s-\frac{\omega_R}{\pi}\right).
\end{equation}
Substituting the spectral power into the background integral, the delta function fixes the emission redshift
\begin{equation}
z_e=\frac{\omega_R}{\pi f}-1,
\end{equation}
and its \(1/f\) Jacobian cancels the frequency prefactor, giving
\begin{gather}
\nonumber \Omega_{\mathrm{GW}}(f)
=
\frac{1}{\rho_c c^2}
\left.\frac{dt_L}{dz}\right|_{z_e}
\int dM_{\mathrm{BH}}\,d\chi
\\
\times\int_0^{t_e}dt_{\mathrm{form}}
\frac{d^2\dot n}{dM_{\mathrm{BH}}\,d\chi}  
P_{\mathrm{GW}}\!\left(
t_e-t_{\mathrm{form}}-t_{\mathrm{sat}}^{nlm}
\right).
\end{gather}
Here, \(M_{\mathrm{BH}}=M_\BHi\), \(t_e=t(z_e)\), and the dependence of the cloud properties on \(M_{\rm BH}\) and \(\chi\) is implicit. The expression vanishes outside the allowed emission-redshift range. Neglecting the binding-energy correction made \(\omega_R\), and hence \(z_e\), independent of the BH parameters.

When dissipation is short compared with cosmological and formation-rate evolution timescales, the formation-time integral reduces to
\begin{equation}
\begin{aligned}
&\int_0^{t_e}dt_{\mathrm{form}}\,
\frac{d^2\dot n}{dM_{\mathrm{BH}}\,d\chi}(M_{\mathrm{BH}},\chi,t_{\mathrm{form}})
P_{\mathrm{GW}}\!\left(
t_e-t_{\mathrm{form}}-t_{\mathrm{sat}}^{nlm}
\right)
\\
&\qquad\simeq
\frac{d^2\dot n}{dM_{\mathrm{BH}}\,d\chi}
\left(M_{\mathrm{BH}},\chi,t_e-t_{\mathrm{sat}}^{nlm}\right)
\mathcal{M}_c^{\mathrm{max}}c^2.
\end{aligned}
\end{equation}
As mentioned, this recovers the instantaneous-emission prescription, including the saturation delay; formation and emission epochs can additionally be identified when that delay is negligible. In this case, the formula for the power is irrelevant, as only ${\cal M}_c$ enters. For depletion times much longer than the elapsed dissipation time, the integral instead counts accumulated saturated clouds weighted by their approximately constant power \(\mathcal{M}_c^{\mathrm{max}}c^2/\tau_{\mathrm{GW}}\).

Retaining the full integral is necessary when dissipation spans appreciable cosmological evolution. Assigning the same energy emitted by today entirely to the earlier formation redshift applies excessive redshifting and underestimates the frequency-integrated background, while the bias at a fixed frequency can have either sign.

\subsection{Vector clouds}
\label{sec:vector_clouds}

We also consider a real, minimally coupled massive vector field,
neglecting self-interactions and couplings to ordinary matter.
We retain the dominant hydrogenic state
$|n,\ell,j,m\rangle=|1,0,1,1\rangle$, where $j$ denotes the total
angular momentum~\cite{Baumann:2019eav}.
We apply the superradiance condition and mass-extraction relation
of Eqs. \eqref{eq:supalphacond} and~\eqref{mfinal} with $m=1$, omitting subsequent spin extraction
by the $|2,1,2,2\rangle$ level.

For the saturation time, we use the vector occupation-number growth rate~\cite{Baryakhtar:2017ngi,
Baumann:2019eav}
\begin{equation}
\Gamma_{\rm V}
=\frac{4c^3}{G M_{\rm BHi}}\,\alpha_i^7
 \Delta_i\bigl(1-\chi_i^2+\Delta_i^2\bigr),
\label{eq:vector_growth_rate}
\end{equation}
with $\Delta_i=\chi_i(1-\alpha_i/\alpha_{\rm crit})$.
At small coupling and fixed nonzero spin, this reduces to
$\Gamma_{\rm V}\simeq 4\chi_i\alpha_i^7c^3/(G M_{\rm BHi})$,
compared with the $\alpha_i^9$ scaling of the scalar $211$ level.

For the luminosity in Eq.~(19), we use the $m=1$ vector Kerr power
from \textsc{SuperRad} evaluated along the saturation
curve~\cite{Siemonsen:2022yyf,Siemonsen:2019ebd}. Our fit is
\begin{equation}
F_{\rm Kerr}^{\rm V}(\alpha_f)=\alpha_f^{10}
\begin{cases}
 b_0+b_1\alpha_f+b_2\alpha_f^2,
 &0<\alpha_f<0.17,\\[2pt]
 \exp\!\left[\displaystyle\sum_{k=0}^{6}d_kT_k(x)\right],
 &0.17\leq\alpha_f\leq0.5,
\end{cases}
\label{eq:vector_kerr_fit}
\end{equation}
with $x=(\alpha_f-0.335)/0.165$ and coefficients given in
Appendix~\ref{ApFit}. At fixed black-hole mass and cloud mass
fraction, the $\alpha_f^{10}$ vector power gives stronger emission
and a shorter depletion time at small coupling than
the $\alpha_f^{14}$ power of the scalar $211$ level.

%%%%%%%%%%%%%%%%%%%%%%%%%%%%%%%%%%%%%%%%%%%%%%%%
\section{\label{signal}The populations and final signal}
%%%%%%%%%%%%%%%%%%%%%%%%%%%%%%%%%%%%%%%%%%%%%%%%

The astrophysical input to the SGWB calculation is the black hole formation rate density $\frac{d^2 \Dot{n}}{dM_{\rm BH} d \chi}$, where $M_{\rm BH}$ and $\chi$ are mass and spin at birth, respectively. Although stellar-mass BHs, IMBHs, and supermassive BHs arise from very different astrophysical environments, their population models share some common structures. 
In each case, we begin from a population of parent systems and integrate over their properties, weighted by the probability that a given parent hosts or produces a black hole and by the relation between the parent and black-hole masses and spin. 

Schematically, for $M_X$ denoting the mass variable characterizing the parent population, 
\begin{equation} \label{schematicpop}
    \frac{d \Dot{n}}{d M_{\mathrm{BH}}}(z) = \sum_{\mathclap{\substack{\text{parent}\\ \text{types}}}}\ \int d M_X \ R_p(M_X,z_p) K_p(M_X,z_p).
\end{equation}
Here, $R_p(M_X,z_p) \equiv \frac{d \Dot{n}_p}{d M_X}$ is the formation-rate density of parent objects in the parent parameter space, and $K_p(M_X,z_p(z);M_{\rm BH})$ gives the differential yield of BH remnants of mass $M_{\rm BH}$ at redshift $z$ from the given parent. The redshift $z_p$ denotes the epoch at which the relevant parent system is formed. 

Finally, specifying the spin distribution $p(\chi|M,z)$ gives
\begin{equation}
    \frac{d^2 \Dot{n}}{d M_{\mathrm{BH}} d \chi} = p(\chi|M_{\mathrm{BH}},z) \frac{d \Dot{n}}{d M_{\mathrm{BH}}}
\end{equation}
As the baseline choice, we take the birth spin to be independent of mass and redshift and uniformly distributed. We define
\begin{equation} \label{spindist}
    \mathcal{U}(a,b) = \begin{cases}
        \frac{1}{b-a} , & a\leq\chi\leq b, \\
        0, & \rm otherwise.
    \end{cases}
\end{equation}
The fiducial spin distribution is taken as $\mathcal{U}(0,1)$, while the optimistic one is taken as $\mathcal{U}(0.5,1)$, and the pessimistic one is taken as $\mathcal{U}(0,0.5)$. The spin distribution remains a major astrophysical uncertainty in the final sensitivity estimates.

The three cases considered below then differ only in the astrophysical ingredients entering Eq.~\eqref{schematicpop}. For stellar BHs, the parents are ZAMS (zero-age main-sequence stellar) progenitors; for IMBHs they are bound stellar clusters, and for supermassive they are galaxies. 
\begin{figure*}[t]
    \centering
    \includegraphics[width=
    \textwidth]{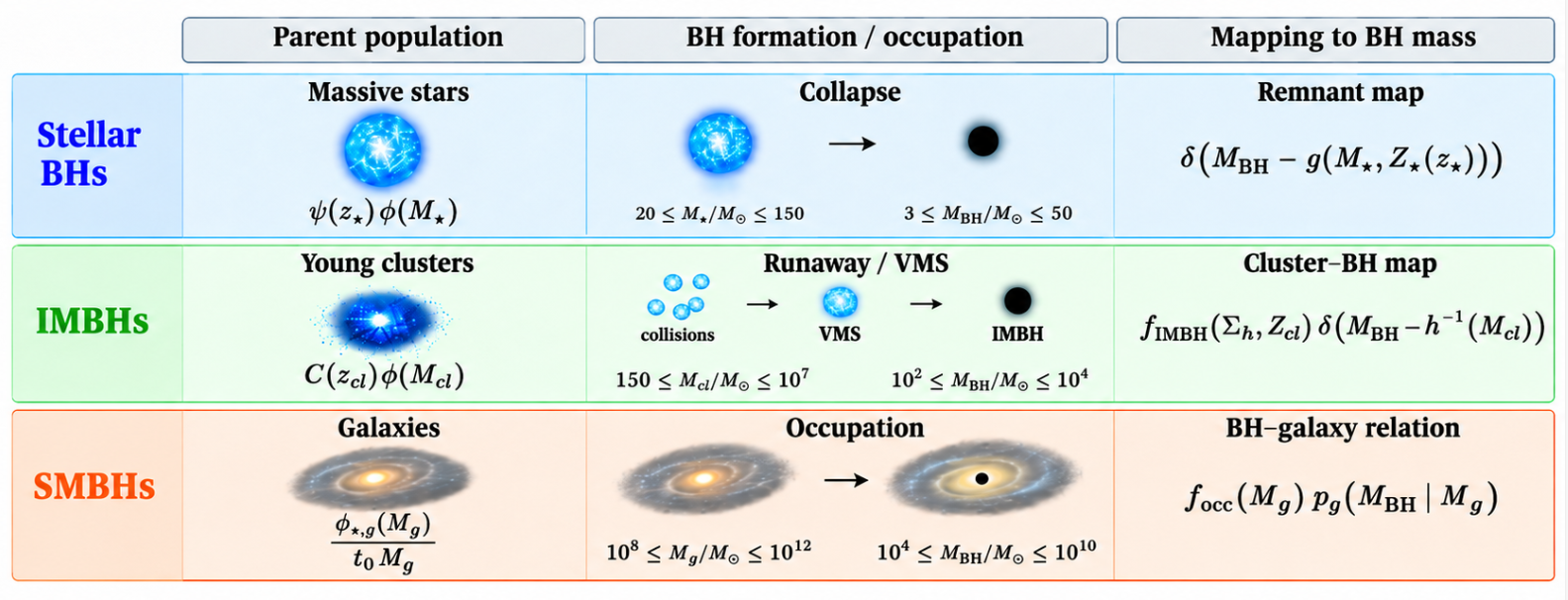}
    \caption{For each population, the black-hole mass distribution is constructed from a parent population, a formation or occupation factor, and a mapping from the parent mass to the black-hole mass. The parent populations are stellar progenitors for stellar BHs, young stellar clusters for IMBHs, and early and late types of galaxies for supermassive BHs. The corresponding ingredients are defined in the subsections below. } 
    \label{popschematic}
\end{figure*}

%%%%%%%%%%%%%%%%%%%%%%%%%%%%%%%%%%%%%%%%%%%%%%%%%%
\subsection{Stellar Mass BHs}
%%%%%%%%%%%%%%%%%%%%%%%%%%%%%%%%%%%%%%%%%%%%%%%%%%

We first consider stellar-mass black holes formed by the collapse of massive stars. The parent population consists of  ZAMS stars, labeled by their initial mass $M_\star$ \cite{Fryer:2011cx}.  The mass distribution can then be written as \cite{Yuan:2021ebu}
\begin{equation}
    \frac{d \Dot{n}}{dM_{\mathrm{BH}}}(z) = \int dM_\star \ R_\star(M_\star,z_\star) K_\star(M_\star,z_\star(z);M_{\mathrm{BH}}).
    \label{eq:ddotndMstel}
\end{equation}
The progenitor birth redshift $z_\star$ is given by inverting
\begin{equation}
\label{eq}
t_L(z_\star) = t_L(z)+\tau\pa{\frac{M_\star}{M_\odot}},
\end{equation}
where $t_L(z)$ is the lookback time at redshift $z$, and $\tau\pa{\frac{M_\star}{M_\odot}}$ is the lifetime of the star with initial mass $M_\star$ \cite{Yuan:2021ebu}. If $t(z_\star) $ is $\le0$ or greater than the age of the universe, the progenitor could not have formed. 

The stellar lifetime is approximated by the zero-metallicity no-mass-loss fit of Schaerer \cite{Schaerer:2001jc},
\begin{equation}
    \log_{10} \tau (x_\star) = 9.785 -3.759x_\star + 1.413 x_\star^2 -0.186x_\star^3 ,
\end{equation}
with $\ x_\star \equiv \log_{10} \pa{\frac{M_\star}{M_\odot}}$. We use this as a simple lifetime prescription for massive progenitors, following previous SGWB calculations~\cite{Schaerer:2001jc,Brito:2017zvb,Yuan:2021ebu}. It should not be interpreted as a full metallicity-dependent stellar-evolution model. 

%%%%%%%%%%%%%%%%%%%%%%%%%%%%%%%%%%%%%%%%%%%%%
\subsubsection{Parent Distribution}
%%%%%%%%%%%%%%%%%%%%%%%%%%%%%%%%%%%%%%%%%%%%%

The formation rate of ZAMS can be written as 
\begin{equation}
    R_\star(M_\star,z_\star) = \psi(t(z_\star)) \f(M_\star), 
\end{equation}
where $\psi(z)$ is the star-formation rate (SFR) density, and $\phi(M_\star)$ is the initial mass function, which is the number distribution of newly formed stars normalized per unit total stellar mass formed.

The  SFR  density is given by
\begin{equation} \label{sfr}
    \psi(z) = \nu \frac{a\exp[b(z-z_m)]}{a-b+b\exp[a(z-z_m)]},
\end{equation}
with $\nu=0.178,M_\odot{\rm yr}^{-1}{\rm Mpc}^{-3}$, $z_m=2.00, a=2.37, b=1.80$. This is the Springel--Hernquist functional form with the parameter values used in Ref.~\cite{Yuan:2021ebu}. 

The initial mass function is taken to be the Salpeter form,
\begin{equation}
\label{eq}
\phi(M_\star)=\mathcal{N}M_\star^{-2.35},
\end{equation}
over the mass range
\begin{equation}
\label{eq}
0.1\,M_\odot\leq M_\star\leq 100\,M_\odot.
\end{equation}
To get the number formation rate of stars, we need to normalize the initial mass function as in \cite{matteucci2021modelling},
\begin{equation}
\label{eq}
\int_{0.1M_\odot}^{100M_\odot}
dM_\star \ M_\star \phi(M_\star)=1,
\end{equation}
which fixes $\mathcal{N}$. With this convention, $M_\star\phi(M_\star)dM_\star$ is the fraction of the total stellar mass formed in stars with initial masses in $[M_\star,M_\star + d M_\star]$.

%%%%%%%%%%%%%%%%%%%%%%%%%%%%%%%%%%%%%%%%%%%%%
\subsubsection{BH formation}
%%%%%%%%%%%%%%%%%%%%%%%%%%%%%%%%%%%%%%%%%%%%%

The mapping of the star mass to BH mass is packaged in a deterministic progenitor-to-remnant map\footnote{Note that this function is 
a conditional rate for $M_{\rm BH}$. To write it in terms of a $\delta$-function in terms of $M_\star$ one needs to consider the standard determinant coming from the change of variables. This term is not present (at least not explicitly) in some of the previous works. Others, such as \cite{TsukadaEtAl2019,Tsukada:2020lgt}, include it. The difference can be a factor of ${\mathcal O}(5)$, depending on the mass.} $g(M_\star,\zeta_\star)$ 
\begin{equation}
    K_\star(M_\star,z_\star;M_{\mathrm{BH}},z) = \d(M_{\mathrm{BH}}-g(M_\star,\zeta_\star)), 
\end{equation}
with the metallicity variable $\zeta_\star(M_\star,z_\star)$ entering the remnant map as
\begin{equation}
\label{eq}
\zeta_\star=\frac{Z_{\rm mean}(z_\star)}{Z_\odot}.
\end{equation}
Here, $Z_{\rm mean}(z_\star)$ is the mean metallicity at progenitor formation and $Z_\odot=0.0196$ is the solar metallicity~\cite{Yuan:2021ebu}. 

We use the approach given in \cite{Fryer:2011cx} and first get the average metallicity at a given redshift $Z(z)$ \cite{Belczynski:2016obo}
\begin{equation}
   Z_{\mathrm{mean}}(z)
=
\frac{\sqrt{10}\,y(1-R)}{\rho_b}
\int_z^{20}
\frac{\psi_{\rm EC}(z')}{(1+z')H(z')}\,dz',
\end{equation}
with return fraction $R=0.27$, metal yield $y=0.019$, and baryon density $\rho_b = 2.77 \times 10^{11} \ \Omega_b h_0^2 M_\odot \rm Mpc^{-3}$\ where\footnote{Note that $h_0=0.7$ is not the value we are using in other expressions, such as in Eq.~\eqref{eq:Omeganf}. Since we base our inferred estimates on simulations run with this cosmology, we prefer to be a bit inconsistent and use both values. The mistake we are making is tolerable, given the nature of our estimates.} $\Omega_b = 0.045$, $h_0 = 0.7$, $H(z) =H_0 \sqrt{\Omega_M(1+z)^3 + \Omega_\Lambda}$. Here, $\psi_{\rm EC}(z) = 0.015 \frac{(1+z)^{2.7}}{1 + [(1+z)/2.9)]^{5.6}}$ is the extinction corrected star formation rate \cite{Belczynski:2016obo}.
Then, 
\begin{widetext}
\begin{equation}
g(M_\star,\zeta_\star)=
\begin{cases}
1.3\,M_\odot, & \hspace{-.1cm} M_\star\le 11\,M_\odot,\\[4pt]
\Big[1.1+0.2\,e^{(M_\star/M_\odot-11)/4}
 -(2+\zeta_\star)\,e^{2(M_\star/M_\odot-26)/5}\Big]M_\odot,
 & \hspace{-1.5cm} 11\,M_\odot<M_\star\le 30\,M_\odot,\\[4pt]
\min\Big\{33.35\,M_\odot+(4.75+1.25\,\zeta_\star)(M_\star-34\,M_\odot),\;
 M_\star-\sqrt{\zeta_\star}\,(1.3\,M_\star-18.35\,M_\odot)\Big\},
 & M_\star>30\,M_\odot.
\end{cases}
\end{equation}
\end{widetext}

If this remnant map is locally invertible, the delta function evaluation is more straightforward, and so we stick with this simplification. This picture becomes more complicated if one considers more advanced collapse mechanisms, like PPISN \cite{Woosley2017PPISN}. The inverse is taken after the sum is performed over all the possible parents. In particular, multiple stars can give the same BH mass.  We restrict the stellar-collapse black-hole mass range to
\begin{equation}
\label{eq}
3\,M_\odot\leq M_\BHi\leq 50\,M_\odot.
\end{equation}
The lower cut is consistent with the ranges of frequencies of interest and removes neutron-star remnants and the uncertain low-mass compact-object gap. The upper cut is consistent with the baseline treatment of isolated stellar-collapse black holes in Refs.~\cite{Brito:2017zvb,Yuan:2021ebu}.

%%%%%%%%%%%%%%%%%%%%%%%%%%%%%%%%%%%%%%%%%%
\subsection{Intermediate Mass BHs}
%%%%%%%%%%%%%%%%%%%%%%%%%%%%%%%%%%%%%%%%%%

We extend the method used for stellar BHs by first identifying the formation channel(s). Then, as we did for stellar BHs, we integrate over all possible progenitors coming from that channel(s). Several formation channels have been proposed for IMBHs \cite{GreeneStraderHo2020}:
\begin{enumerate}
    \item \textbf{Fast Runaway} - In a sufficiently dense, massive cluster, the most massive stars segregate to the center and go through repeated collisions to form a VMS (very massive star), which then collapses to form an IMBH. This is the likely dominant contribution. 
    \item \textbf{Slow Runaway} - Similar to above, but instead of a star, a stellar BH grows via repeated mergers in the center. The issue here is that recoil and ejection after each merger usually tend to kick these out of the cluster and stop further mergers.
    \item \textbf{Metal free stellar remnants} - A metal free heavy star explodes. This usually happens at $z \geq 15$, and there are not many expected events, but can give a subdominant contribution. 
    \item \textbf{Direct collapse seeds} - Gas directly collapses to form an IMBH. They are also usually rare, but can be found in nuclei of clusters. 
\end{enumerate}

Recent numerical studies \cite{paiella2025seedssuccessgrowingheavy,Rantala:2024crf} suggest that fast runaway stellar collisions can be a particularly efficient IMBH formation mechanism in dense and young clusters. We therefore adopt the fast-runaway channel as the fiducial contribution in the present analysis. The other channels are assumed to be subdominant and hence neglected. 

In the fast runaway channel, the properties of the resultant IMBH are determined primarily by the mass of its host cluster. The parent then is the cluster with mass parameter $M_{\mathrm{cl}}$, and the general formula becomes
\begin{equation}
    \frac{d \Dot{n}}{dM} = \int dM_\mathrm{cl} \ R_{\mathrm{cl}}(M_\mathrm{cl},z_\mathrm{cl}) K_\mathrm{cl}(M_\mathrm{cl},z_\mathrm{cl},M_{\mathrm{BH}}).
    \label{eq:ddotndM}
\end{equation}
Unlike the stellar case, we neglect the short delay between cluster formation, runaway stellar collisions, and the collapse of the very massive star. The cluster formation redshift and the IMBH formation redshift are therefore assumed to be the same quantity, i.e. 
\begin{equation}
    z_\mathrm{cl} \approx z.
\end{equation}
This is motivated by results from \cite{Rantala2026,Freitag:2005yd} where they found that collisionally grown stars reach their peak masses in $\mathcal{O}(\mathrm{Myr})$ timescales. Since $\mathcal{O}(\mathrm{Myr}) \ll H^{-1}(z)$ over the redshift range relevant to our population, we can neglect the formation times.

%%%%%%%%%%%%%%%%%%%%%%%%%%%%%%%%%%%%%%%%%%
\subsubsection{Parent Distribution}
%%%%%%%%%%%%%%%%%%%%%%%%%%%%%%%%%%%%%%%%%%

The equivalent of SFR will be the cluster formation rate $C(z)$, and the equivalent of the initial mass function will be the initial cluster mass function $\F(M_{\rm cl})$, which is the number distribution of newly formed clusters normalized per unit total cluster mass formed. Then, 
\begin{equation}
    R_{\mathrm{cl}}(M_\mathrm{cl},z_\mathrm{cl}) = C(z) \F(M_{\mathrm{cl}})
\end{equation}

The clustered star formation rate density (the part of star formation that ends up in bound clusters) is written as~\cite{Kruijssen2012OnTF} 
\begin{equation}
    C(z) = \G(z) \psi(z),
\end{equation}
where $\psi$ is the cosmic SFR from Eq.~\eqref{sfr} and $\G(z)$ is the cluster formation efficiency.  This efficiency usually depends on the local star formation environment and is expected to evolve with redshift \cite{Kruijssen2012OnTF}. The values range from 0.01 to 0.7 for a given cluster, but since it is estimated that up to $30-35$ percent of all stars in the Universe were once formed in bound stellar clusters \cite{Kruijssen2012OnTF}, we take it to be $0.3$, even though it is expected to be higher at higher redshifts \cite{Rantala2026}. 

The initial cluster mass function of young clusters is approximately described by the low-mass part of a Schechter-like distribution \cite{Ma2019SelfconsistentPC} 
\begin{equation}
    \F(M_{\mathrm{cl}}) \propto M_{\mathrm{cl}}^{-2}, \quad \int d M_{\mathrm{cl}}  \ M_\mathrm{cl}\Phi(M_{\mathrm{cl}})   = 1,
\end{equation}
where the second equality is its mass normalization condition to fix the proportionality constant, with the integral being over the cluster mass range of interest.  With this convention, $M_{\mathrm{cl}}\Phi(M_{\mathrm{cl}})dM_{\mathrm{cl}}$ is the fraction of the total cluster mass formed in clusters with initial masses in $[M_{\mathrm{cl}},M_{\mathrm{cl}} + d M_{\mathrm{cl}}]$. The cluster mass range is taken as $150 M_\odot \leq M_{\rm cl} \leq 10^7 M_\odot$. 

%%%%%%%%%%%%%%%%%%%%%%%%%%%%%%%%%%%%%%%%%%
\subsubsection{BH formation}
%%%%%%%%%%%%%%%%%%%%%%%%%%%%%%%%%%%%%%%%%%

The formation kernel combines the probability of a successful
collisional runaway with the mass of the resulting IMBH.
Assuming one IMBH per successful cluster and neglecting intrinsic
scatter in its mass at fixed cluster properties, we write
\begin{equation}
    K_{\mathrm{cl}}(M_{\mathrm{cl}},z_{\mathrm{cl}},M_{\mathrm{BH}})
    =
    f_{\mathrm{IMBH}}(\Sigma_h,Z)\,
    \delta\!\left(M_{\mathrm{BH}}-h^{-1}(M_{\mathrm{cl}})\right),
\end{equation}
where $h^{-1}(M_{\mathrm{cl}})$ gives the remnant mass for the
adopted cluster properties.
The quantity $f_{\mathrm{IMBH}}(\Sigma_h, Z)$ is the probability that a cluster with half-mass surface density $\Sigma_h$ and mean metallicity $Z$ \footnote{We neglect the metallicity distribution at fixed redshift, which nonlinearly affects the formation rate.} undergoes a successful collisional runaway and forms an IMBH. We are being conservative in assuming that only one IMBH forms per cluster. The delta function gives the mass of the resulting IMBH as a deterministic function of the cluster mass, redshift, and cluster-size normalization. The assumption of monotonicity is not crucial, but we keep it nevertheless for simplicity.

To obtain the relation between $M_{\mathrm{BH}}$ and $M_{\mathrm{cl}}$, we first relate the half-mass surface density to the mass of the cluster. The definition of the half-mass surface density is~\cite{Ferrone2023TheEP,Rantala2026}
\begin{equation} \label{Sigmah}
    \S_h = \frac{M_{\mathrm{cl}}}{2 \p R_h^2} = \frac{M_{\mathrm{cl}}}{2 \p \left(\frac{r_h}{1.3}\right)^2}.
\end{equation}
Here, $R_h$ is the projected half-mass radius, and $r_h$ is the three-dimensional half-mass radius. The initial cluster mass-radius relation can be parametrized as  \cite{Rantala2026}
\begin{equation} \label{rhpc}
    \frac{r_h}{\rm pc} = \frac{f_h R_4}{1.3} \left(\frac{M_{\mathrm{cl}}}{10^4 M_\odot} \right)^\beta,
\end{equation}
with $\beta=0.180$ and $R_4 = 2.365$. The parameter $f_h$ is the cluster-size normalization constant and controls the normalization of the birth radius. Substituting Eq.~\eqref{rhpc} into Eq.~\eqref{Sigmah} gives 
\begin{equation}
    \Sigma_h \approx 2.24 f_h^{-2} \left(\frac{M_{\mathrm{cl}}}{M_\odot} \right)^{0.64} \ M_\odot \ \rm pc^{-2}.
\end{equation}
Once this is done, we relate $\S_h$ to $M_{\mathrm{BH}}$ using \footnote{The Heaviside theta function is defined as $\theta_H(x) = \begin{cases}
    0, \ x<0 \\ 1, \ x>0 
\end{cases}$ } \cite{Rantala2026}
\begin{gather}
\nonumber \frac{M_{\mathrm{BH}}}{M_{\odot}}
=
\theta_{\mathrm{H}}\!\bigl(\Sigma_{\mathrm{h}}-\Sigma_{\mathrm{crit}}(Z)\bigr)
\left\{
A(Z)\,\log_{10}\!\left(\frac{\Sigma_{\mathrm{h}}}{M_{\odot}\,\mathrm{pc}^{-2}}\right)
 \right. \\
\left. + B(Z)\left(\log_{10}\!\left(\frac{\Sigma_{\mathrm{h}}}{M_{\odot}\,\mathrm{pc}^{-2}}\right)\right)^{2}
+
C(Z)
\right\}. \label{eq:MBHMcl}
\end{gather}
\normalsize
The functions here are given in Table~\ref{tab:coeffs} in appendix \ref{app:fimbh}. We take $Z = {\rm max}(Z_{\rm mean}(z),0.01\, Z_\odot)$ to avoid extending below FROST's lowest simulated metallicity. This assumes that the model's metallicity dependence saturates below the simulated range. The isolated-cluster simulations underlying this mass relation span
$2.3\times10^4 \leq M_{\rm cl}/M_\odot \leq 1.5\times10^5$,
$4.1\times10^3 \lesssim \Sigma_h/(M_\odot\,{\rm pc}^{-2})
\lesssim 2.9\times10^5$, and
$0.01 \leq Z/Z_\odot \leq 1$. We count one IMBH per successful cluster with
$M_{\rm cl}\geq\max(10^4\,M_\odot,M_{\rm BH})$. At fixed $(\Sigma_h,Z)$
we use the same probability for all eligible hosts, extending below
the lightest simulated isolated clusters ($2.3\times10^4\,M_\odot$). We do not put any such caps on $\S_h$. We also apply it to remnants below $300\,M_\odot$. Above the simulated
density range, we extrapolate both the probability and the
isolated-cluster mass relation, extending the latter from
$M_{\rm BH}\simeq2\times10^3\,M_\odot$ to $10^4\,M_\odot$.
Their IMBH branch extends from approximately $10^2\,M_\odot$
to $2\times10^3\,M_\odot$.
Our calculation extends the same mass prescription to
$M_{\rm BH}=10^4\,M_\odot$, extrapolating its dependence on
cluster surface density beyond the calibration domain.
Predictions relying on this upper-mass extension therefore carry
an additional modelling uncertainty and should be interpreted
as conditional forecasts. This extrapolation is distinct from
the metallicity-floor prescription adopted above. 

Combining the cluster mass-surface density relation with the surface density IMBH mass relation gives $M_{\mathrm{BH}} = h^{-1}(M_{\mathrm{cl}})$. The monotonicity assumption is necessary to take this inverse. For signal shapes produced by IMBH distributions, we have two ways to treat $f_h$ as a function of redshift (recall
Eq.~\eqref{rhpc}), see v1 of \cite{Rantala2026}. We either take
\begin{equation}
    f_h(z) = f_h(0) , \ \forall \ z,
    \label{fhconst}
\end{equation}
or
\begin{equation}
    f_h(z) =\begin{cases}
        f_h(0) + k_z z, \ 0 \leq z \leq 10, \\
        f_h(10), \ z \geq 10.
    \end{cases}
      \label{fhlinear}
\end{equation}
Motivated by \cite{Rantala2026}, we take $f_h(0) = 0.125$, and $k_z = -0.01125$.

The last piece of the calculation is $f_{\mathrm{IMBH}}$, which we model as a logistic function; see [\cite{Rantala2026}, v1]. 
\begin{widetext}
\begin{equation}
f_{\rm IMBH} =
\begin{cases}
\dfrac{f_{\max}}
{\left[1+\left(\dfrac{\Sigma_{50}}{\Sigma_h}\right)^{1/d_\Sigma}\right]
 \left[1+\left(\dfrac{Z}{Z_{50}(\Sigma_h)}\right)^{1/d_Z}\right]},
& 10^4 \leq M_{\rm cl}/M_\odot \leq 10^7, 
            \Sigma_h \geq 3\times10^4\,M_\odot\,\mathrm{pc}^{-2} \\[8pt]
0, & \text{otherwise}.
\end{cases}
\end{equation}
\end{widetext}
see App.~\ref{app:fimbh} \footnote{We thank Prof Rantala for providing data from \cite{Rantala2026} for fitting this parameter.}. The characteristic metallicity is taken to depend on the surface density
\begin{equation}
     Z_{50}[\S_h] = A \S_h^k.
\end{equation}
The minimum cluster mass is taken to be $10^4 M_\odot$ as a conservative eligibility cut (\cite{Rantala2026} finds no BHs forming below a cluster mass of $6 \times 10^3 M_\odot$).  They also only do the simulations up to cluster masses of $\sim 10^6 M_\odot$, but we do not expect the physics of the fit to change as we go up to the maximum cluster mass of $10^7 M_\odot$. 

%%%%%%%%%%%%%%%%%%%%%%%%%%%%%%%%%%%%%%%%
\subsection{Supermassive BHs}
%%%%%%%%%%%%%%%%%%%%%%%%%%%%%%%%%%%%%%%%

In the same spirit as the stellar and IMBH populations, we use the local, occupation-corrected massive-black-hole mass function of Burke et al.~\cite{Burke:2024wcf}, which is obtained by combining the galaxy stellar-mass function, the probability that a galaxy hosts a central black hole, and the morphology-dependent relation between black-hole
and galaxy stellar mass. 

With $M_g$ the total stellar mass of a galaxy and $x\equiv\log_{10}(M_g/M_\odot)$, the present-day number density of SMBHs per unit mass is \cite{Burke:2024wcf}
\begin{equation}
\label{eq:Burke}
\frac{dn}{dM_{\rm BH}} = \sum_{g\in\{E,L\}} \int dM_g\, n_g(M_g)\, f_{\rm occ}(M_g)\, p_g(M_{\rm BH}\,|\,M_g),
\end{equation}
where $n_g = \phi_{\star,g}(x)/(M_g\ln 10)$ is the number density of type-$g$ galaxies per unit $M_g$, $f_{\rm occ}$ the probability that a galaxy hosts an SMBH, and $p_g$ is the distribution of its mass (conditional black-hole mass distribution given $M_g$), which we will discuss in Eq.~\eqref{eq:pg}. $E$ denotes early/red galaxies and $L$ denotes late/blue galaxies. This is an occupation kernel, not a formation kernel: it counts the SMBHs present today and says nothing about when they formed. To turn this abundance into the rate that enters Eq.~\eqref{sgwb}, we define a cloud-formation time $t_f$, which yields
\begin{equation}
\label{eq:SMBHrate}
\frac{d\dot n}{dM_{\rm BH}} = \frac{1}{t_f}\,\frac{dn}{dM_{\rm BH}}.
\end{equation}
Assuming one cloud-formation episode per black hole, distributed
uniformly in cosmic time, we set $t_f=t_0$, where $t_0$ is the age
of the Universe. We hold the comoving mass function fixed at its
present value. Since the population ingredients are inferred from
local observations at $z\lesssim0.06$~\cite{Burke:2024wcf}, this
prescription extrapolates them to earlier epochs. The contribution
of early cloud formation to the present background depends on
the subsequent growth and depletion history, so its importance
cannot be inferred from the formation-time distribution alone.
A redshift-dependent mass function would relax this assumption;
see, for example, Ref.~\cite{Brito:2017zvb}.

If we want to write Eq.~\eqref{eq:SMBHrate} as in our master formula, Eq.~\eqref{schematicpop}, we can identify 
\begin{equation}
    R_g(M_g,0) \equiv \frac{\phi_{\star,g}(x)}{t_0 M_g \ln 10}.
\end{equation}

%%%%%%%%%%%%%%%%%%%%%%%%%%%%%%%%%%%%%%%%%%%%%%%%%%%%%%%
\subsubsection{Parent Distribution}
%%%%%%%%%%%%%%%%%%%%%%%%%%%%%%%%%%%%%%%%%%%%%%%%%%%%%%%

For a given galaxy population \(g\), the stellar-mass function per decade, $\phi_{\star,g}(x) \equiv \frac{dn_g}{d\log_{10}M_g}$, is written as 
\begin{equation}
    \phi_{\star,g}(x)
    =
  (\ln 10) e^{-10^{(x-x_\star)}}
    \sum_i
    \phi^\star_{i,g}
    10^{(\alpha_{i,g}+1)(x-x_\star)} .
    \label{eq:burke_gsmf}
\end{equation}
Using the red/blue galaxy mass functions of Baldry et al.~\cite{Baldry:2011fj}, the parameters are
\begin{equation}
    x_\star=10.72,
\end{equation}
together with:
\begin{align}
 \hspace{-.2cm} \text{early/red:}\quad&
  (\phi^\star_1,\alpha_1)
     =(3.25\times10^{-3}\,{\rm Mpc}^{-3},-0.45),
  \nonumber\\
  &
  (\phi^\star_2,\alpha_2)
     =(0.08\times10^{-3}\,{\rm Mpc}^{-3},-1.45),
  \\
 \hspace{-.2cm}  \text{late/blue:}\quad&
  (\phi^\star_1,\alpha_1)
     =(0.71\times10^{-3}\,{\rm Mpc}^{-3},-1.45).
\end{align}
Thus, early/red galaxies follow a double-Schechter function, whereas
late/blue galaxies follow a single-Schechter function. 

%%%%%%%%%%%%%%%%%%%%%%%%%%%%%%%%%%%
\subsubsection{BH Occupation}
%%%%%%%%%%%%%%%%%%%%%%%%%%%%%%%%%%%

The occupation kernel in Eq.~\eqref{eq:Burke} is the probability density, in $M_{\rm BH}$, that a type-$g$ galaxy of mass $M_g$ hosts a central black hole of mass $M_{\rm BH}$ (all at redshift $z\approx 0)$,
\begin{equation}
\begin{split}
&K_g(M_g, M_{\rm BH}) =\\& ~~~~~f_{\rm occ}(x_g)\, p_g(M_{\rm BH}|M_g)=f_{\rm occ}(x_g)\frac{P_g(y|x_g)}{M_{\rm BH}\ln 10},
\end{split}
\end{equation}
where we used the variable $x_g \equiv \log_{10}(M_g/M_\odot)$ and $y \equiv \log_{10}(M_{\rm BH}/M_\odot)$.
Multiplying by $f_{\rm occ}$, rather than by the active or detectable fraction, makes Eq.~\eqref{eq:Burke} the mass function of all central black holes, active or not~\cite{Burke:2024wcf}.
 
The black-hole occupation fraction is parametrized as 
\begin{equation}
    f_{\rm occ}(x_g)
    =
    \left(
      1+\delta\,e^{-\theta(x_g-x_{50})}
    \right)^{-1/\delta},
    \
    x_{50}\equiv
    \log_{10}\!\left(\frac{M_{\star,50}}{M_\odot}\right).
    \label{eq:burke_focc}
\end{equation}
Here \(x_{50}\) controls the transition mass\footnote{For the generalized logistic form in Eq.~\eqref{eq:burke_focc} \(M_{\star,50}\) is the characteristic inflection mass and is not, for general \(\delta\), exactly the mass at which \(f_{\rm occ}=1/2\).}, \(\theta\) its steepness,
and \(\delta\) its shape. Burke et al.~\cite{Burke:2024wcf} infer these parameters jointly
from X-ray, radio, and optical-variability detections and
non-detections, using the priors
\begin{equation}
    x_{50}\sim\mathcal{U}(5,12),
    \quad
    \delta\sim\mathcal{U}(0,50),
    \quad
    \theta\sim\mathcal{U}(0,50),
\end{equation}
with $\mathcal{U}(a,b)$ defined as in Eq.~\eqref{spindist}. They do not provide a unique best-fit triplet
\((x_{50},\delta,\theta)\) defining the mass function; instead, the
joint posterior is propagated to the final black-hole mass function.
The resulting constraints imply
\(f_{\rm occ}(10^8M_\odot)\gtrsim0.90\) and
\(f_{\rm occ}(10^7M_\odot)\gtrsim0.39\) at \(95\%\) credibility. Burke et al.~\cite{Burke:2024wcf} assume a universal occupation fraction for the early- and late-type populations and assume that active and inactive galaxies
have the same occupation fraction.  

The conditional black-hole mass distribution is taken to be Gaussian
in \(y\),
\begin{equation}
\label{eq:pg}
    P_g(y|x_g)
    =
    \frac{1}{\sqrt{2\pi}\sigma_g}
    \exp\!\left[
      -\frac{(y-\mu_g(x_g))^2}{2\sigma_g^2}
    \right],
\end{equation}
with
\begin{equation}
    \mu_g(x_g)=a_g+b_g(x_g-10.5).
\end{equation}
The morphology-dependent coefficients adopted from
Greene et al.~\cite{GreeneStraderHo2020} and scatter from \cite{Burke:2024wcf}, where $E$ denotes early and $L$ denotes late, are 
\begin{align}
  a_{E}=7.89\pm0.09,
  b_{E}=1.33\pm0.12,
  \sigma_{E}=0.30~{\rm dex},
  \\
  a_{L}=6.70\pm0.13,
  b_{L}=1.61\pm0.24,
  \sigma_{L}=0.30~{\rm dex}.
\end{align}

We also directly use results from reference~\cite{Caputo:2026rle}, where they replace this construction with fitted upper, central, and lower curves from the \(1\sigma\) region of the total mass function from \cite{Burke:2024wcf}. Using Eq.~\eqref{eq:SMBHrate}, the final rates read:
\begin{align}
\label{eq:SMBHu}
\pa{\frac{d \Dot{n}}{dM_{\mathrm{BH}}}}_{\rm opt} = \pa{\frac{d \Dot{n}}{dM_{\mathrm{BH}}}}_{\rm Burke} ^{\rm upper\;1\sigma},
\\ \label{eq:SMBHf}
\pa{\frac{d \Dot{n}}{dM_{\mathrm{BH}}}}_{\rm fid} = \pa{\frac{d \Dot{n}}{dM_{\mathrm{BH}}}}_{\rm Burke} ^{\rm central},
\\ \label{eq:SMBHd}
\pa{\frac{d \Dot{n}}{dM_{\mathrm{BH}}}}_{\rm pess} = \pa{\frac{d \Dot{n}}{dM_{\mathrm{BH}}}}_{\rm Burke} ^{\rm lower\;1\sigma},
\end{align}
where the upper and lower curves are taken directly from \cite{Caputo:2026rle}, while the fiducial is built from the formulae of this section (following \cite{Burke:2024wcf}). Note that the fiducial also appears in \cite{Caputo:2026rle}, with similar values.
These curves are not obtained by independently shifting
\(x_{50}\), \(\delta\), or \(\theta\) by one standard deviation:
they represent the result of propagating the correlated 
posterior from \cite{Burke:2024wcf} through Eq.~\eqref{eq:Burke}. At
\(M\lesssim10^5M_\odot\), their separation should therefore
be interpreted mainly as a systematic uncertainty associated with
the occupation fraction and the extrapolation of the
\(M_{\rm BH}-M_g\) relation. Below \(M\sim10^4M_\odot\),
the construction becomes a particularly uncertain extrapolation. 

%%%%%%%%%%%%%%%%%%%%%%%%%%%%%%%%%%%%%%%%%%
\subsubsection{Simplified Fit}
%%%%%%%%%%%%%%%%%%%%%%%%%%%%%%%%%%%%%%%%%%

A simplified power law distribution is also considered in \cite{Babak:2017tow} based on \cite{Barausse:2012fy}
\begin{equation}
    \frac{d \Dot{n}}{d \ \log_{10} M_{\mathrm{BH}}} = \frac{0.005}{t_0}\left(\frac{M_{\mathrm{BH}}}{3 \times 10^6 M_\odot} \right)^{-0.3} \ \text{Mpc}^{-3}. \label{powerlaw}
\end{equation}
This mass distribution is only valid for masses $10^4 M_\odot \leq M_{\mathrm{BH}} \leq 10^7$, and $z<3$. For masses beyond $10^7 M_\odot$, the slope actually dips much faster, but those sources contribute subdominantly to the signal.

%%%%%%%%%%%%%%%%%%%%%%%%%%%%%%%%%%%%%%%%
\subsection{The Final Signal}
%%%%%%%%%%%%%%%%%%%%%%%%%%%%%%%%%%%%%%%%

\begin{figure*}[t]
    \centering
    \includegraphics[width=0.48\textwidth]{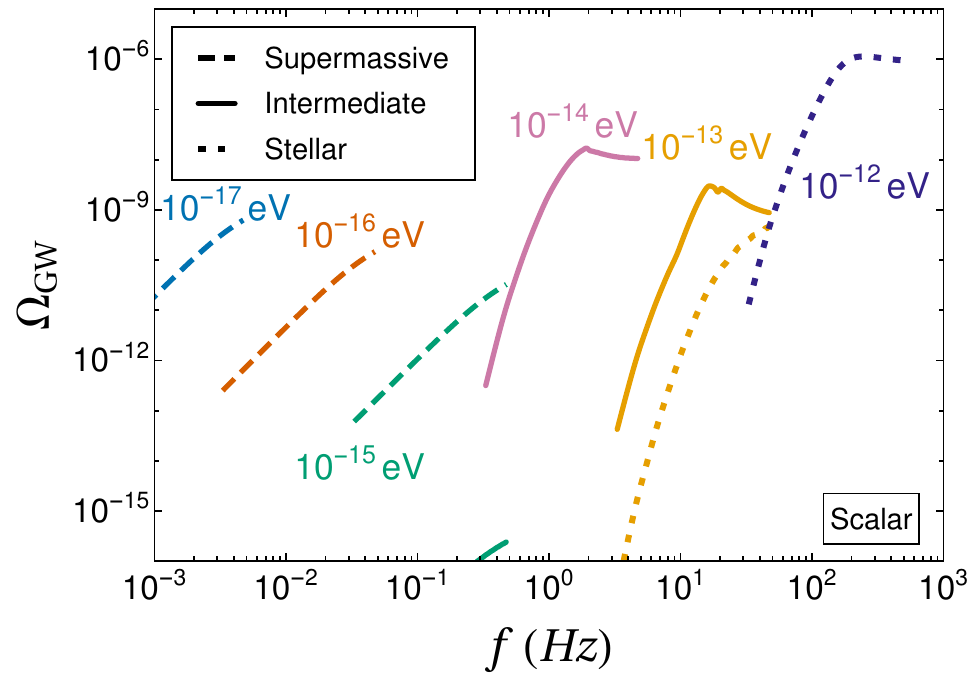}
    \hfill
    \includegraphics[width=0.48\textwidth]{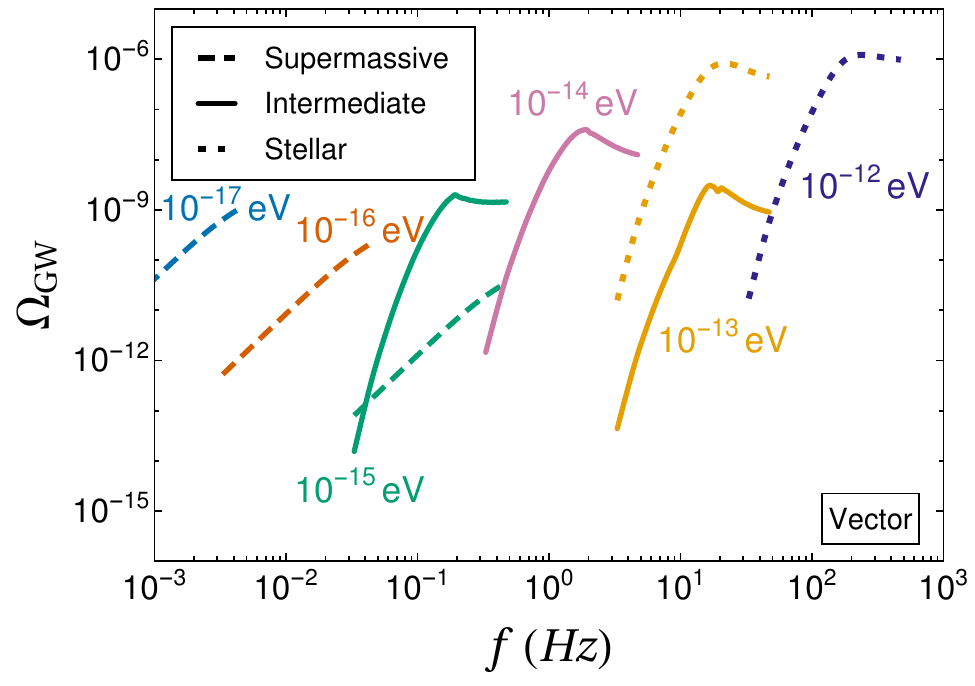}
    \caption{
    Gravitational-wave energy-density spectra $\Omega_{\rm GW}(f)$
    from scalar (left) and vector (right) boson clouds.
    Colours denote the labelled boson masses.
    Dashed curves show the SMBH contribution for the power-law
    mass function, solid curves show the IMBH contribution with
    $f_h=0.125$ in Eq.~\eqref{rhpc}, and dotted curves show the
    stellar-mass black-hole contribution.
    Together with the initial-spin distribution
    $\chi_i\sim\mathcal{U}(0,1)$ for all three populations,
    these choices define our reference population model.
    We adopt $H_0=70\,\mathrm{km\,s^{-1}\,Mpc^{-1}}$.
    The small dip in the IMBH spectrum at
    $\m=10^{-13}\,\mathrm{eV}$ arises from the metallicity
    prescription in Table~\ref{tab:coeffs}.
    }
    \label{fig:results}
\end{figure*}

Figure~\ref{fig:results} shows the separate contributions of
stellar-mass, intermediate-mass and supermassive black holes to
the scalar and vector backgrounds for our reference population
model. The spectra partially overlap, with the dominant contribution
depending on frequency, boson mass and field spin.
At $\m=10^{-15}\,\mathrm{eV}$, SMBHs dominate the scalar peak near
$0.47\,\mathrm{Hz}$, while IMBHs dominate the vector peak near
$0.20\,\mathrm{Hz}$. At $\m=10^{-13}\,\mathrm{eV}$, IMBHs dominate
the scalar peak and stellar-mass black holes dominate the vector peak.

At fixed boson mass, lighter hosts have smaller $\alpha$, where
superradiant growth and GW emission are less strongly suppressed
for the dominant vector mode than for the scalar mode. This helps
explain the greater contribution of lighter hosts to the vector
background. For the detectability forecasts in the next section,
we sum the three contributions at each frequency for a fixed boson
mass and determine both the peak and the signal-to-noise ratio
from the total spectrum.

Our forecasts neglect boson self-interactions, and some displayed
masses are already disfavoured within this approximation.
The GWTC-5 spin-population analysis excludes scalar axion masses
$1.7\times10^{-14}\lesssim\m/\mathrm{eV}\lesssim3.3\times10^{-12}$
at 95\% confidence within its adopted natal-spin and merger-delay
model~\cite{Ning:2026ebu}. For vectors, the union of published
individual-event spin exclusions spans approximately
$1.1\times10^{-14}\lesssim\m/\mathrm{eV}\lesssim5.3\times10^{-12}$
at the 90\% level, assuming an available superradiant spin-down
time of at least $10^5\,\mathrm{yr}$; see Fig.~4 of
Ref.~\cite{LIGOScientific:2026hex} and references therein.
These constraints remain conditional on the inferred source
properties and boson dynamics. We retain predictions within
the excluded intervals as theoretical benchmarks. Interactions
strong enough to weaken these bounds would also require a
consistent revision of the cloud evolution and resulting forecasts.

%%%%%%%%%%%%%%%%%%%%%%%%%%%%%%%%%%%%%%%%%%%%%%%%%%%%%%%%
\section{\label{pisc}PISCs and Detectability}
%%%%%%%%%%%%%%%%%%%%%%%%%%%%%%%%%%%%%%%%%%%%%%%%%%%%%%%%

A detector noise curve describes the sensitivity at each individual frequency, but it does not by itself provide a direct detectability criterion for a broadband stochastic signal. The signal-to-noise ratio in this case receives contributions from the full frequency range over which the signal and detector overlap. Consequently, a signal may be detectable even when no individual frequency bin appears particularly significant. 

Power-law-integrated sensitivity curves (PLISC) account for this frequency integration by considering a family of power-law spectra \cite{Thrane:2013oya}. They therefore provide a useful representation for stochastic backgrounds that are well approximated by a power law across the detector band. The superradiance backgrounds considered here are instead peaked (cf. Fig.~\ref{fig:results}), and generally cannot be described by a single power law. A comparison with a PLISC would therefore be only qualitative.

To give a more quantitative picture, we instead use \textit{peak-integrated sensitivity curves} (PISC), following the construction introduced in Ref.~\cite{Schmitz:2020syl}. Each spectrum can be written as 

\begin{equation}
\Omega_{\mathrm{signal}}(f)
=
\Omega_{\mathrm{signal}}^{\mathrm{peak}}(\{\Upsilon_i\})\,
\mathcal{S}(f,f_{\mathrm{peak}}).
\end{equation}
where $f_{\mathrm{peak}}$ is the peak frequency, $S(f,f_{\mathrm{peak}})$ is the shape normalized as $S(f_{\mathrm{peak}},f_{\mathrm{peak}})=1$, and $\Upsilon_i$ are the model parameters. For an SNR threshold $\varrho_\star$, we define the shape dependent peak-integrated sensitivity as \footnotesize
\begin{equation}
\Omega_{\mathrm{PIS}}(f_{\mathrm{peak}})
=
\left(
n_{\mathrm{det}}\, t_{\mathrm{obs}}
\int_{f_{\min}}^{f_{\max}} df\,
\left(
\frac{\mathcal{S}(f,f_{\mathrm{peak}})}
{\Omega_{\mathrm{noise}}(f)}
\right)^2
\right)^{-1/2},
\end{equation} \normalsize
where $n_{\rm det}=1$ for adopted auto-power sensitivites and $n_{\rm det} =2$ for cross-correlation searches.
Then the integrated SNR can be written as 
\begin{equation}
    \varrho = \frac{\Omega_{\mathrm{signal}}^{\mathrm{peak}}(\{p_i\})}{\Omega_{\mathrm{PISC}}(f_{\mathrm{peak}})}.
\end{equation}
In the following discussion, we will take the SNR threshold to be $1$. The PISC therefore represents, at each peak frequency, the minimum peak amplitude required to obtain unit SNR. A superradiance spectrum is reduced to a single point in the $(f_{\mathrm{peak}},\Omega_{\mathrm{signal}}^{\mathrm{peak}})$ plane, but the complete frequency dependence of the spectrum has already been included in the construction of the corresponding PISC.

A single PISC is sufficient only when the normalized signal shape is fixed. In the present problem, however, the shape changes across the different black-hole populations and model parameters. For a chosen mass distribution model, the SGWB shapes are almost identical for different boson masses. The same thing happens for stellar populations. 
\begin{figure*}[t]
    \centering
    \includegraphics[width=0.49\textwidth]{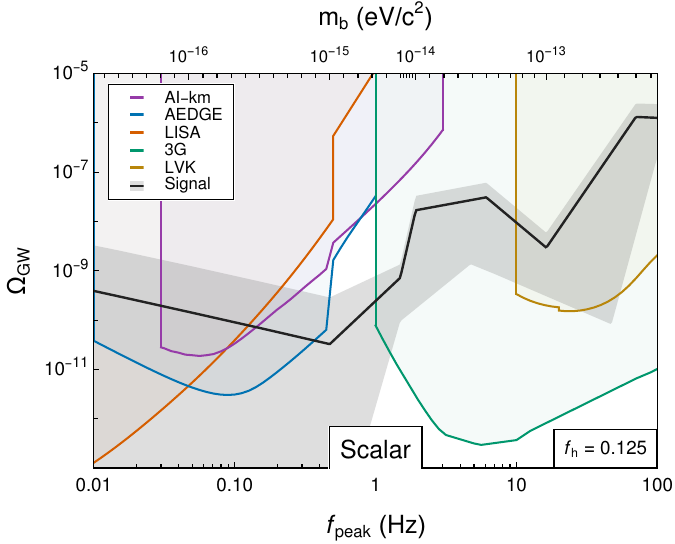}\hfill
    \includegraphics[width=0.49\textwidth]{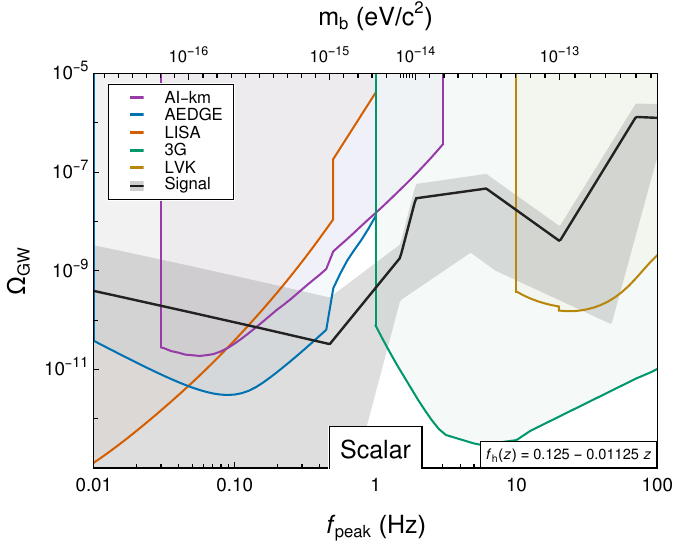}
    \par\smallskip
    \includegraphics[width=0.49\textwidth]{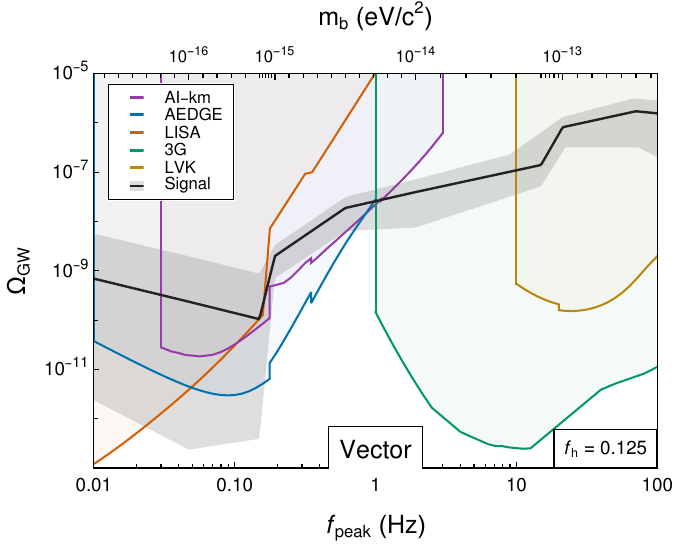}\hfill
    \includegraphics[width=0.49\textwidth]{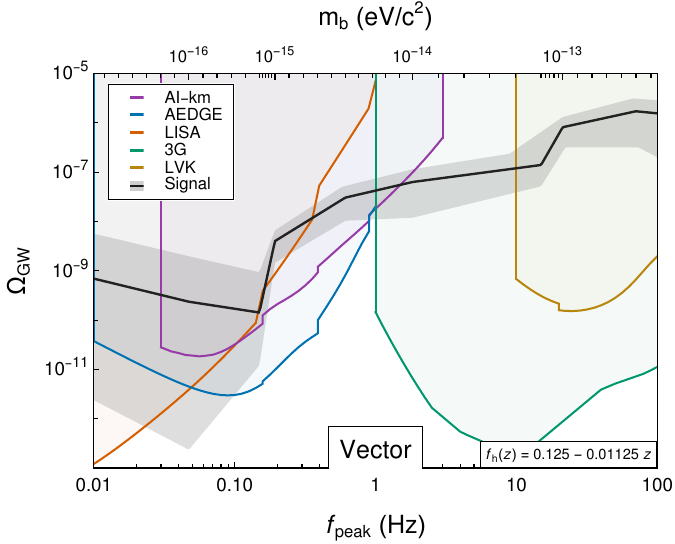}
    \caption{Predicted SGWB peak amplitudes and peak-integrated
    sensitivity curves (PISCs) for scalar clouds (top) and vector
    clouds (bottom). The IMBH population uses $f_h=0.125$ (left)
    or $f_h(z)=0.125-0.01125\min(z,10)$ (right).
    Each coloured curve gives the peak amplitude required for unit SNR for the template adopted at that $f_{\rm peak}$. At a hard switch, the two adjacent templates can give different sensitivities at the same peak frequency. The resulting steps and sharp changes of slope are artefacts of the template choice. The black curve shows the signal peaks for the power-law SMBH
    mass distribution of Eq.~\eqref{powerlaw} and initial black-hole
    spins $\chi_i\sim\mathcal{U}(0,1)$. The upper and lower edges of
    the grey band use, respectively, the optimistic SMBH model of
    Eq.~\eqref{eq:SMBHu} with $\chi_i\sim\mathcal{U}(0.5,1)$ and
    the pessimistic model of Eq.~\eqref{eq:SMBHd} with
    $\chi_i\sim\mathcal{U}(0,0.5)$.
    For AI-km and AEDGE, we approximate the sky- and
    polarisation-averaged squared response by
    $(4/15)|R_{\rm opt}(f)|^2$. LISA uses its sky-averaged
    sensitivity, while 3G and LVK use the overlap reduction
    functions for an isotropic background. The mass ticks on the top axes represent the mass values that correspond to the peak frequency. See App \ref{app:mass_peak} for more on their distribution.}
    \label{fig:combined}
\end{figure*}

For scalars, AI-km, AEDGE and LISA switch from the SMBH to the IMBH
template at $f_{\rm peak}=0.5\,\mathrm{Hz}$, while ET and LVK switch
from the IMBH to the stellar template at $20\,\mathrm{Hz}$. For vectors,
the three low-frequency detectors use templates at
$\log_{10}(\mu/\mathrm{eV})=(-17,-15,-14.5,-14)$ in succession.
The switches occur at $(0.177,0.349,1.094)\,\mathrm{Hz}$ for fixed
$f_h$ and $(0.158,0.390,0.900)\,\mathrm{Hz}$ for evolving $f_h$.
ET switches at $8.3$ and $15\,\mathrm{Hz}$, and LVK at $20\,\mathrm{Hz}$.

We consider \textit{five} proposed gravitational-wave detectors spanning complementary frequency ranges: the kilometre-scale concept of terrestrial baseline atomic interferometers  (AI-km), the Atomic Experiment
for Dark Matter and Gravity Exploration (AEDGE), the Laser
Interferometer Space Antenna (LISA), LVK and a concept associated with 3G detectors of ground laser interferometers (we will consider the Einstein Telescope for concreteness). For each detector, we construct an effective
energy-density noise spectrum,
\begin{equation}
    \Omega_{\rm noise}(f)
    = \frac{2\pi^2 f^3}{3H_0^2}\,S_h^{\rm eff}(f),\label{eq:Omeganf}
\end{equation}
where $S_h^{\rm eff}(f)$ denotes the corresponding effective
strain-noise power spectral density, and we adopt
$H_0=67.4\,\mathrm{km\,s^{-1}\,Mpc^{-1}}$.
The peak-integrated sensitivity curves (PISCs) are obtained
by integrating the detector sensitivity against the
normalised spectral shapes of the predicted stochastic
gravitational-wave backgrounds.

%%%%%%%%%%%%%%%%%%%%%%%%%%%%%%%%%%%%%%%%%%%%%%%%%%%%%%%%
\paragraph{AI-km.}
We use AI-km to denote the prospective kilometre-scale terrestrial
atom interferometer outlined in the AICE technical
proposal~\cite{Arduini:2026vxb}. For the stochastic sensitivity
calculation, we adopt a baseline $L=1\,\mathrm{km}$ and a fixed
broadband response with interrogation time $T=7\,\mathrm{s}$,
large-momentum-transfer order $n=4\times10^4$, and $Q=1$, using
the $698\,\mathrm{nm}$ clock transition of ${}^{87}\mathrm{Sr}$.
We treat this operating point as an idealised sensitivity benchmark:
for a single-loop sequence, the arm separation
$n(\hbar k/m_{\rm Sr})T\simeq1.84\,\mathrm{km}$ exceeds the shaft
length, where $k=2\pi/\lambda$.
We assume $N_s=100$ equally spaced atomic sources, each with an
independent phase-readout noise amplitude spectral density
$\delta\phi_0=10^{-5}\,\mathrm{rad}/\sqrt{\mathrm{Hz}}$.
Combining their phase measurements gives an effective noise on the
phase difference across the full baseline of
$\delta\phi_{\rm eff}=3.43\times10^{-6}\,
\mathrm{rad}/\sqrt{\mathrm{Hz}}$.\footnote{An atomic source supplies
a cloud of atoms at a given station along the shaft. Interrogating
that cloud with the common laser pulses yields one local
interferometer phase measurement per shot. To estimate the phase
difference $\Delta\phi$ across the shaft, we fit the measured phases
to $\phi_j=\phi_{\rm c}+u_j\Delta\phi+\epsilon_j$, where
$u_j=j/(N_s-1)$ for $j=0,\ldots,N_s-1$ and $\phi_{\rm c}$ is an
unknown common phase. For independent readout noises of equal
spectral density, the least-squares estimate has phase-noise
amplitude $\delta\phi_{\rm eff}
=\delta\phi_0/\sqrt{\sum_j(u_j-\tfrac12)^2}
=\delta\phi_0\sqrt{12(N_s-1)/[N_s(N_s+1)]}$.
This is the equally spaced, shot-noise-limited scaling of
Ref.~\cite{Badurina:2022ngn}.}
We assume four years of observation at this setting and include
atom shot noise only, neglecting gravity-gradient noise and other
correlated disturbances.

%%%%%%%%%%%%%%%%%%%%%%%%%%%%%%%%%%%%%%%%%%%%%%%%%%%%%%%%

\paragraph{AEDGE.}
We model AEDGE as two strontium atom interferometers on satellites
separated by $L=4.4\times10^7\,\mathrm{m}$ and interrogated on the
$698\,\mathrm{nm}$ clock transition~\cite{AEDGE:2019nxb}.
We assign $\delta\phi_{\rm diff}=10^{-5}\,
\mathrm{rad}/\sqrt{\mathrm{Hz}}$ to the differential phase readout
of the satellite pair. For the stochastic sensitivity calculation,
we hold $T=5\,\mathrm{s}$ and $Q=1$ fixed throughout the four-year
observation. The pulse budget $2Q(2n-1)+1\leq1000$ and the
wave-packet separation limit $n(\hbar k/m_{\rm Sr})T\leq0.9\,
\mathrm{m}$ allow $n\leq250$ and $n\leq27$, respectively.
The light-travel time between satellites imposes the tighter
condition $2(n-1)L/c\leq T$, giving
$n\leq1+\lfloor cT/(2L)\rfloor=18$. We therefore evaluate the
frequency-dependent phase response at $(n,T,Q)=(18,5\,\mathrm{s},1)$.
The sequence lasts $2QT=10\,\mathrm{s}$, within the $300\,\mathrm{s}$
duration limit. For both atom-interferometer PISCs, we approximate
the sky- and polarisation-averaged squared response by
$(4/15)|\mathcal R_{\rm opt}(f)|^2$, where
$\mathcal R_{\rm opt}(f)$ is the optimally oriented differential
phase response per unit strain.

%%%%%%%%%%%%%%%%%%%%%%%%%%%%%%%%%%%%
\paragraph{LISA.}
For LISA, we adopt the analytic sky-averaged instrumental
sensitivity model of Robson, Cornish and Liu
\cite{Robson:2018ifk}, with an interferometer arm length
$L=2.5\times10^9\,\mathrm{m}$ and characteristic transfer
frequency $f_*=c/(2\pi L)$. The instrumental strain-noise
power spectral density is approximated by
\begin{equation}
    S_h^{\rm LISA}(f)
    =\frac{10}{3L^2}
    \left[
        P_{\rm OMS}(f)
        +\frac{4P_{\rm acc}(f)}{(2\pi f)^4}
    \right]
    \left[
        1+\frac{3}{5}\left(\frac{f}{f_*}\right)^2
    \right],
\end{equation}
where $P_{\rm OMS}$ and $P_{\rm acc}$ denote the optical
metrology and test-mass acceleration noise spectra,
respectively. We adopt the reference values
$1.5\times10^{-11}\,\mathrm{m}/\sqrt{\mathrm{Hz}}$
for the optical metrology noise and
$3\times10^{-15}\,\mathrm{m\,s^{-2}}/\sqrt{\mathrm{Hz}}$
for the acceleration noise, including their standard
frequency-dependent corrections. We assume an observation
time of $T_{\rm obs}=4\,\mathrm{yr}$. Our baseline sensitivity
includes instrumental noise alone; the residual Galactic
binary confusion foreground is not included.

%%%%%%%%%%%%%%%%%%%%%%%%%%%%%%%%%%%%
\paragraph{3G Detectors.}
We adopt the PSD for ET to be concrete in our calculations here. For ET, we adopt the ET-D xylophone sensitivity model \cite{Hild:2010id,Branchesi:2023mws},
combining the low- and high-frequency interferometer noise
contributions. The PSD from  Cosmic Explorer is similar enough that we do not consider it independently \cite{LIGOScientific:2016wof}. The strain-noise power spectral density
$S_n^{\rm ET-D}(f)$ is obtained by squaring the tabulated
amplitude spectral density and interpolating logarithmically
over the available frequency range
$1\,\mathrm{Hz}\leq f\leq10^4\,\mathrm{Hz}$.
We consider the triangular ET configuration comprising
three interferometers with opening angles of $60^\circ$,
and include the three possible cross-correlation pairs.
Adopting a frequency-independent overlap reduction factor
$\gamma_{\rm ET}=-3/8$, we construct the effective noise
spectrum as
\begin{equation}
    \Omega_{\rm noise}^{\rm ET}(f)
    =\frac{10\pi^2 f^3}{3H_0^2}
    \frac{S_n^{\rm ET-D}(f)}
    {\sqrt{3}\,|\gamma_{\rm ET}|}.
\end{equation}
We assume an observation time of $T_{\rm obs}=4\,\mathrm{yr}$
and use the standard cross-correlation normalisation in
constructing the PISC. The factor $\sqrt{3}$ accounts for
the idealised combination of three detector pairs.
Our forecast neglects correlated instrumental and
environmental noise and does not extrapolate the ET-D
sensitivity beyond its tabulated frequency range. 

%%%%%%%%%%%%%%%%%%%%%%%%%%%%%%%%%%%%
\paragraph{LVK}
For LVK, we consider the four-detector network comprising
LIGO Hanford, LIGO Livingston, Virgo and KAGRA.
We adopt the fixed sensitivity benchmark provided in
LIGO-T2200043-v3~\cite{LVKNoise:T2200043v3}, using the
A+ design curve for both LIGO detectors, the low-noise O5
target for Virgo, and the KAGRA $128\,\mathrm{Mpc}$ curve.
The one-sided strain-noise power spectral densities
$S_{n,I}(f)$ are obtained by squaring the tabulated amplitude
spectral densities and interpolating logarithmically,
restricting the analysis to
$10\,\mathrm{Hz}\leq f\leq5000\,\mathrm{Hz}$.
For an isotropic, unpolarised background, we combine all six
cross-correlation pairs, retaining the frequency-dependent
overlap reduction functions $\gamma_{IJ}(f)$ determined by
the detector positions and orientations~\cite{Allen:1997ad}.
In the weak-signal limit, the effective network noise is
\begin{equation}
    \Omega_{\rm noise}^{\rm LVK}(f)
    =\frac{10\pi^2 f^3}{3H_0^2}
    \left[
        \sum_{I<J}
        \frac{|\gamma_{IJ}(f)|^2}
        {S_{n,I}(f)S_{n,J}(f)}
    \right]^{-1/2},
\end{equation}
where the overlap functions are normalised to unity for
coincident, coaligned right-angle interferometers
\cite{Allen:1997ad,Thrane:2013oya}.
We assume $T_{\rm obs}=4\,\mathrm{yr}$ of coincident observation
with unit duty cycle and construct the PISC using the standard
$2T_{\rm obs}$ cross-correlation normalisation and
$\varrho_\star=1$.
The sum already includes the contribution of all detector pairs.
Our forecast neglects correlated instrumental and environmental
noise and does not extrapolate the sensitivity curves beyond
their tabulated ranges.

Figure~\ref{fig:combined} compares the predicted signal peak amplitudes with the corresponding PISCs. Their shapes reflect the frequency-integrated overlap of the adopted signal template with the detector sensitivity. In particular, the joins at \(f_{\mathrm{peak}}=0.5\) and \(20\,\mathrm{Hz}\) arise from our piecewise choice of supermassive, intermediate-mass, and stellar black-hole templates. These joins are features of the template prescription and do not represent discontinuities in the instrumental noise. Consequently, a signal peak must be compared with the PISC constructed using its corresponding spectral shape; the resulting detectability criterion accounts for the full spectrum within the detector band.
We show our results for the total GW spectrum, compared to PISCS sensitivities of different detectors in Fig.~\ref{fig:combined} (see App.~\ref{app:mass_peak} for the connection between $\mu$  and $f$ shown in the two horizontal axes of the plot). The spectrum has a band structure corresponding to optimistic, fiducial, or pessimistic distributions of BHs. We also show the predictions for constant or linear $f_h$ cases. For the reference population model, the scalar SNR remains below unity for all five detectors at the sampled masses $\mu=10^{-15}$ and $10^{-14.5}\,\mathrm{eV}$. For vectors, at least one detector exceeds SNR three at every sampled mass from $10^{-17}$ to $10^{-12}\,\mathrm{eV}$. For the pessimistic fixed-$f_h$ case, ET is still efficient at the sampled half-decade masses from $10^{-14}$ to $10^{-12}\,{\rm eV}$. LISA and AEDGE also reach the vector signal at $10^{-17}$ and $10^{-15}\,{\rm eV}$, respectively, and LVK reaches the scalar signal at $10^{-12.5}\,{\rm eV}$. An extension to lower or higher masses can be found in previous works on LISA and LVK, e.g.~\cite{TsukadaEtAl2019,Baryakhtar:2017ngi,BritoEtAl2017PRL}. Regarding the masses of interest, these works also overlap partially with us, but recall that IMBHs were not included, and hence our analysis also extends the reach of these detectors. This is clearly indicated by the IMBH curves in Fig.~\ref{fig:results} that overlap with the ET reach.

%%%%%%%%%%%%%%%%%%%%%%%%%%%%%%%%%%%%
\section{Resolvable sources}
\label{sec:individual}
%%%%%%%%%%%%%%%%%%%%%%%%%%%%%%%%%%%%

Individual boson clouds can produce detectable, nearly monochromatic
gravitational waves~\cite{Brito:2017zvb,Isi:2018pzk}.
Using the cloud evolution, black-hole populations and detector sensitivities
introduced above, we consider the expected number of individually resolvable
clouds and the prospects for a directed search towards the IMBH candidate
in $\omega$~Centauri.

%%%%%%%%%%%%%%%%%%%%%%%%%%%%%%%%%%%%
\subsection{Single-source sensitivity}
\label{sec:det_snr}
%%%%%%%%%%%%%%%%%%%%%%%%%%%%%%%%%%%%

In the dominant-quadrupole approximation, we define
$h_+=h_0(1+\cos^2\iota)/2\cos\Phi$, $h_\times = h_0  \cos \iota \sin \Phi$ and 
$\Phi(t) = 2\pi f t + \Phi_0$ is the GW phase at the observed frequency
$f = f_s/(1+z)$, neglecting the frequency drift~
\cite{Isi:2018pzk}.
Integrating the GW energy flux over emission directions gives
\begin{equation}
h_0(a)=\frac{1}{2\pi f_sD_c}
       \left[\frac{10G P_{\rm GW}(a)}{c^3}\right]^{1/2},
\label{eq:det_h0}
\end{equation}
where $a$ is the source-frame time since saturation and $D_c$
is the comoving distance~\cite{Brito:2017zvb}. We use the
monochromatic approximation
$f_s=\omega_R/\pi\simeq\mu/(\pi\hbar)$, with $\mu$ expressed
as a rest energy, neglecting binding-energy corrections and
frequency evolution in the sensitivity calculation. The
luminosity follows the depletion law given above, with
$P_{\rm GW}(a<0)=0$.

For a signal whose phase can be tracked coherently, averaging
the squared matched-filter SNR over sky position, polarisation
and inclination gives~\cite{Brito:2017zvb}
\begin{equation}
\rho^2\equiv\langle\rho_{\rm MF}^2\rangle
\simeq\frac{4}{5S_{\rm eff}(f)}
\int_0^{T_{\rm obs}}\!dt_o\,
h_0^2\!\left(a_0+\frac{t_o}{1+z}\right).
\label{eq:det_rhores}
\end{equation}
Here $t_o$ is observer-frame time, $a_0$ is the cloud age
at the start of the observation, and $S_{\rm eff}$ is the
one-sided effective strain-noise PSD. For independent
instrumental noises,
$S_{\rm inst}^{-1}(f)=\sum_I\mathcal R_I(f)/P_I(f)$, where
$P_I$ is the instrumental PSD and $\mathcal R_I$ is the
sky- and polarisation-averaged response~\cite{Robson:2018ifk}.
These response factors are already included in the adopted
noise curves; the remaining $4/5$ averages over inclination.
For LISA, $S_{\rm eff}$ also includes the unresolved
Galactic-binary foreground~\cite{Robson:2018ifk}.
The time integral retains cloud depletion and is evaluated
analytically; for constant amplitude it reduces to
$h_0^2T_{\rm obs}$.

The coherent counts in Fig.~\ref{fig:det_counts} assume that the
search tracks the Doppler modulation and intrinsic frequency drift
over the full observing time. For LISA we adopt the four-year
coherent sensitivity~\cite{Robson:2018ifk}. For AI-km and AEDGE,
we select the tested, physically allowed configuration $(n,T,Q)$
that maximises the expected count for each boson mass and population
model \footnote{For AI-km, we impose the bounds $n \leq 4 \times 10^4$, $T \leq 7 \rm s$, $n v_{\rm rec} T \leq 1000 \rm m$, and $2QT \leq 14 \rm s$. For AEDGE, we impose $2Q (2n-1) + 1 \leq 1000$, $n v_{\rm rec} T \leq 0.9 \rm m$, and $2QT \leq 300 \rm s$, together with $2(n-1)L/c \leq T$. } Each mass hypothesis uses the full exposure in its selected
configuration.

%%%%%%%%%%%%%%%%%%%%%%%%%%%%%%%%%%%%%%%%%%%%%%%%%%%%%%
\subsection{Expected source counts}
\label{sec:det_results}
%%%%%%%%%%%%%%%%%%%%%%%%%%%%%%%%%%%%%%%%%%%%%%%%%%%%%%

At fixed boson mass, we integrate the black-hole formation histories
over the systems satisfying the sensitivity criterion:
\begin{equation}
\begin{aligned}
N_{\rm res}(\mu)={}&
\sum_p\int dz\,\frac{dV_c}{dz}\int dM_{\mathrm{BH}}\,d\chi
\int_0^{t(z)+T_{\rm obs}/(1+z)}dt_b\\
&\times\frac{d^2\dot n_p}{dM_{\mathrm{BH}}\,d\chi}(M_{\mathrm{BH}},\chi,t_b)\,
\Theta(\varrho_p-\varrho_\star).
\end{aligned}
\label{eq:det_nres}
\end{equation}
Here $d^2\dot n_p/(dM_{\mathrm{BH}}\,d\chi)$ is the formation rate per unit
comoving volume, source-frame time, black-hole mass and spin for
population $p$, and $t_b$ is the black-hole formation time.
The cloud age at the start of observation is
$a_0=t(z)-t_b-t_{\rm sat}$, with no emission before saturation.
The integral therefore counts each system once, including clouds
already emitting and those reaching saturation during the observation.
Retaining their growth and depletion accounts for both short- and
long-lived signals~\cite{Brito:2017zvb}.
No additional redshift factor multiplies the source-frame birth-time
integral.
\begin{figure*}[t]
  \centering
  \includegraphics[width=\textwidth]{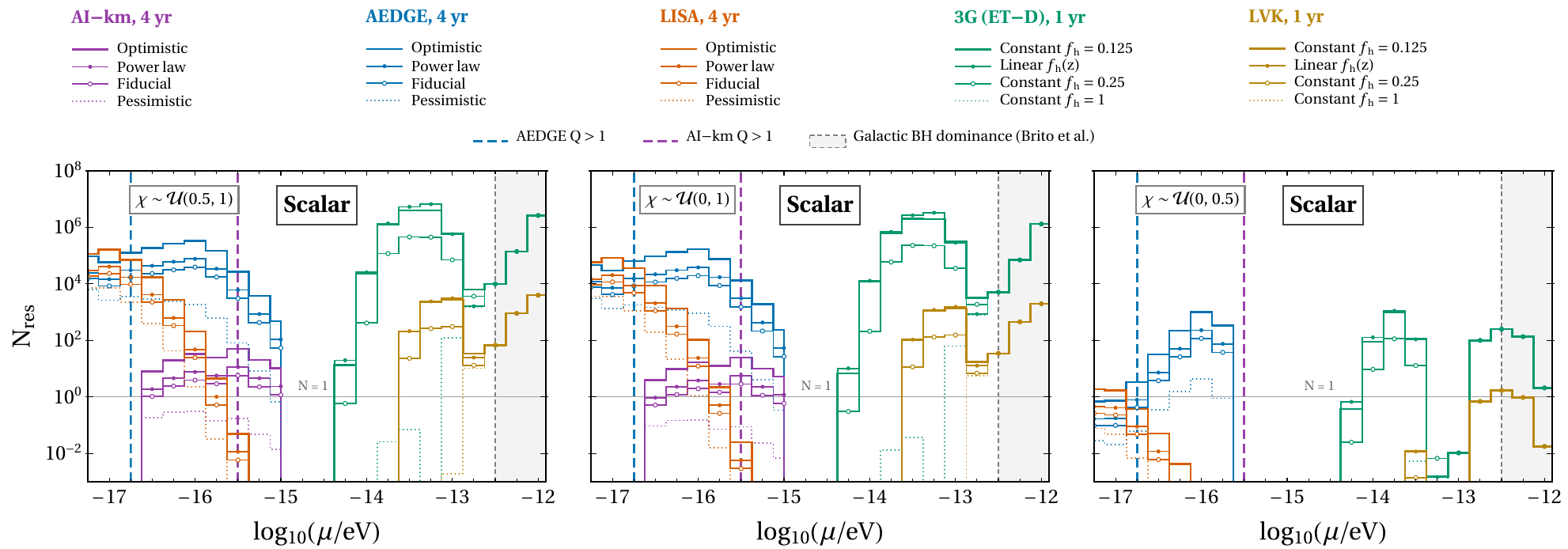}\par
  \nointerlineskip
  \includegraphics[
    width=\textwidth,
    trim=0bp 0bp 0bp 89bp,
    clip
  ]{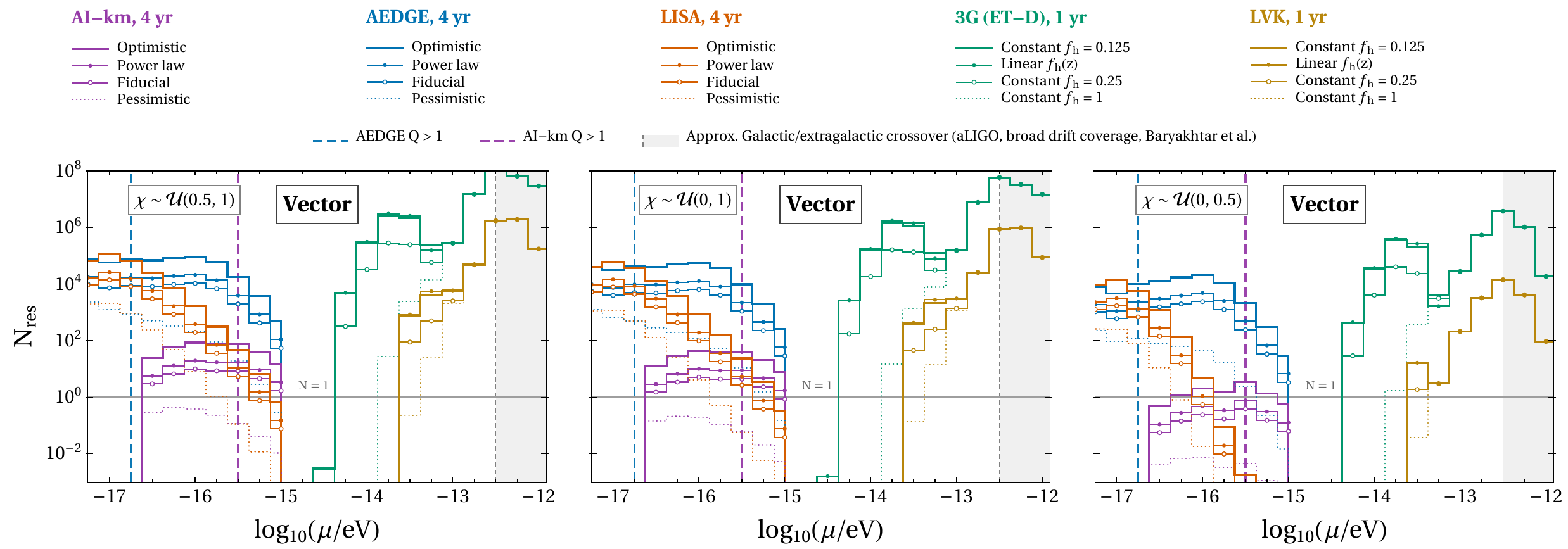}
  \caption{
    Expected number \(N_{\rm res}\) of individually resolvable scalar
    (top row) and vector (bottom row) boson clouds around extragalactic
    black holes. From left to right, the initial black-hole spin \(\chi\)
    is uniform on \([0.5,1]\), \([0,1]\) and \([0,0.5]\).
    Each step gives the expected count for a separate boson-mass
    hypothesis, sampled at \(0.25\)-dex intervals.
    We require a coherent signal-to-noise ratio \(\varrho\geq 8\),
    with \(\varrho^2\) averaged over sky position, polarisation and
    inclination. For LVK, \(\varrho\) is the network signal-to-noise ratio.
    The four-year forecasts for AI-km (purple), AEDGE (blue) and LISA
    (orange) compare the power-law supermassive black-hole mass function
    with the optimistic, fiducial and pessimistic Burke models.
    The one-year forecasts for 3G (green, ET-D noise) and LVK (gold)
    include both stellar-mass and intermediate-mass black holes.
    Only the intermediate-mass contribution depends on \(f_h\), so the
    four curves for each detector overlap where stellar-mass black holes
    dominate.
    At each boson mass and for each population and spin model, the atom
    interferometers use the tested \((n,T,Q)\) configuration that
    maximises \(N_{\rm res}\). The vertical dashed lines mark the masses at and
    above which all models select a resonant configuration (\(Q>1\)),
    \(10^{-16.75}\,\mathrm{eV}\) for AEDGE and
    \(10^{-15.5}\,\mathrm{eV}\) for AI-km. The upper limit on \(Q\) varies with boson mass, reaching \(Q_{\max}=7\) for AI-km and \(Q_{\max}=25\) for AEDGE.
    In the scalar row, grey shading indicates the mass range where
    Galactic stellar-mass black holes can dominate the resolvable LIGO
    counts~\cite{Brito:2017zvb}. In the vector row, the shading begins
    near the mass above which extragalactic sources dominate the
    Advanced LIGO forecast for a search covering a broad range of
    frequency drifts~\cite{Baryakhtar:2017ngi}.%
  }
  \label{fig:det_counts}
\end{figure*}

Figure~\ref{fig:det_counts} shows the expected numbers of individually
resolvable scalar and vector clouds. For the power-law SMBH mass
function and initial spins $\chi_i\sim\mathcal{U}(0,1)$, the four-year
LISA counts peak at $\mu=10^{-17}\,\mathrm{eV}$ for both fields, with
$2.1\times10^4$ scalar and $1.5\times10^4$ vector clouds. The AEDGE
counts peak at $\mu=10^{-16}\,\mathrm{eV}$, with $3.8\times10^4$ scalar
and $1.3\times10^4$ vector clouds. AI-km reaches $5.7$ scalar clouds
at $\mu=3.2\times10^{-16}\,\mathrm{eV}$ and about $10$ vector clouds at
$\mu=10^{-16}\,\mathrm{eV}$. With the same mass function, the high-spin
prior $\mathcal{U}(0.5,1)$ raises the AI-km peaks to about $11$ scalar
and $20$ vector clouds. The low-spin prior $\mathcal{U}(0,0.5)$ reduces
them to $1.4\times10^{-4}$ and $0.78$, respectively.

For the one-year ground-based forecasts, we take $f_h=0.125$. The scalar contribution with $\chi_i\sim\mathcal{U}(0,1)$ from IMBHs has
a broad maximum for 3G, reaching $2.00\times10^6$ clouds at
$\mu=3.2\times10^{-14}\,\mathrm{eV}$ and $1.96\times10^6$ at
$5.6\times10^{-14}\,\mathrm{eV}$. For LVK, this contribution peaks at
$1.35\times10^3$ clouds at $\mu=10^{-13}\,\mathrm{eV}$. The vector
contribution from IMBHs with $\chi_i\sim\mathcal{U}(0,1)$ peaks at $1.4\times10^6$ clouds for 3G at
$\mu=1.8\times10^{-14}\,\mathrm{eV}$ and $2.1\times10^3$ for LVK at
$\mu=5.6\times10^{-14}\,\mathrm{eV}$. At $\mu=10^{-13}\,\mathrm{eV}$,
the total LVK vector count rises to $3.0\times10^3$, with about
$40\%$ of the sources hosted by stellar-mass black holes.

At higher boson masses, stellar-mass black holes dominate. At
$\mu=10^{-12}\,\mathrm{eV}$, they yield $1.3\times10^6$ scalar clouds
for 3G and $2.0\times10^3$ for LVK. The largest sampled vector counts
also occur in this stellar-mass population, with $5.9\times10^7$ for
3G at $\mu=3.2\times10^{-13}\,\mathrm{eV}$ and $9.6\times10^5$ for
LVK at $\mu=5.6\times10^{-13}\,\mathrm{eV}$. At these two vector peaks, respectively, only about $26\%$ and $0.1\%$
of the coherently resolvable clouds emit throughout the observing year
with a strain decrease of at most $10\%$.

These are coherent sensitivity forecasts under the population
assumptions above; $N_{\rm res}<1$ indicates a small expected yield,
not an absence of detectable systems.
All curves neglect confusion from unresolved boson clouds, although
the LISA noise includes the Galactic-binary foreground.
Boson-cloud confusion can reduce the resolvable
counts~\cite{Brito:2017zvb}, so the large predicted yields should
be interpreted subject to this omission.

All-sky ground-based searches can reduce the computational cost by
combining power from shorter coherent segments along a trial frequency
track~\cite{LVK2022BosonClouds}. For a one-year search, we adopt minimum detectable strains approximately $19.3$ times the coherent threshold for $365$ one-day segments, or $10.75$ times that threshold for $35$ equal segments of $250.46\,\mathrm{h}$, using the same detector or network response normalisation as the coherent search. We require emission
throughout the year with at most a $10\%$ decrease in strain. This
gives conservative estimates with respect to source duration; the
recovery efficiency of a full search is not simulated.

For $f_h=0.125$ and $\chi_i\sim\mathcal U(0,1)$, the estimated 3G
scalar peaks are about $80$--$600$ clouds for IMBHs and $4$--$20$
for stellar-mass hosts. The corresponding vector peaks are
$10^3$--$5\times10^3$ and $2\times10^2$--$10^3$. For both segment
lengths, the largest 3G vector yield therefore shifts from stellar-mass
hosts to IMBHs near $\mu=1.8\times10^{-14}\,\mathrm{eV}$. For LVK,
stellar-mass vector clouds yield about $6-37$ sources at peak.
The scalar IMBH peak is $0.07$--$0.4$, and the remaining LVK peaks
also stay below unity.

\subsection{Distance reach for direct searches and the
possible IMBH of $\omega$ Centauri}
\label{sec:det_omegacen}

\begin{figure*}[t]
    \centering
    \includegraphics[width=\textwidth]{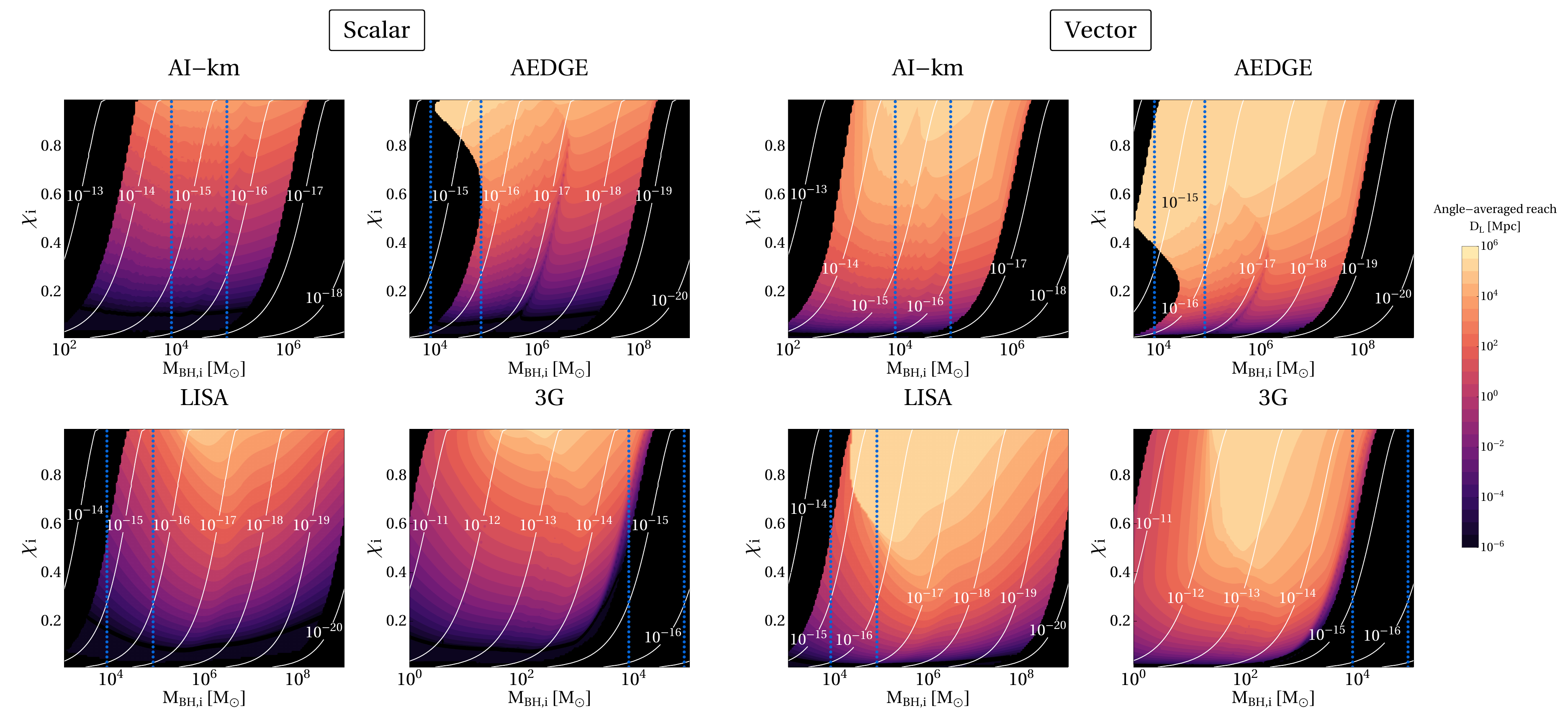}
    \caption{
    Coherent, sky- and orientation-averaged detection reach for
    newly saturated scalar clouds (left four panels) and vector
    clouds (right four panels), with threshold $\rho=8$.
    Colour shows the luminosity-distance reach $D_{L,h}$ in Mpc;
    white contours label the detector-independent $\mu_\star$
    in eV for each field.
    The observing time is $4\,\mathrm{yr}$ for AI-km, AEDGE
    and LISA, and $1\,\mathrm{yr}$ for 3G.
    Dotted vertical lines mark the reference masses
    $8200$ and $8\times10^4\,M_\odot$, placed approximately
    on the initial-mass axis by taking
    $M_{\rm BH,i}\simeq M_{\rm BH,observed}$.
    They do not define a joint confidence interval or constrain
    $\chi_i$. Black denotes zero reach or reach below the
    displayed minimum. Reaches limited by the maximum scanned
    redshift, $z_{\max}=20$, are lower bounds.
    }
    \label{fig:oc_horizons}
\end{figure*}

Figure ~\ref{fig:oc_horizons} 
shows the scalar and vector detection reaches as functions of the
black-hole mass $M_{\rm BH,i}$ and spin $\chi_i$ before superradiant
extraction. For each field, we select at each point the boson mass
$\mu_\star$ that maximises the intrinsic strain at saturation at a
common reference distance. This detector-independent choice need
not maximise a detector's reach. We set the initial post-saturation
age to $a_0=0$ and retain depletion during the observation, without
imposing a source-age or formation-time cut. The maps therefore
describe a favourable benchmark of newly saturated clouds; applying
them to an old remnant requires its cloud-formation and depletion
history.

Using Eqs.~\eqref{eq:det_h0}--\eqref{eq:det_rhores}, we determine
the largest luminosity distance $D_{L,h}$ at which $\rho\geq8$,
where $D_L=(1+z)D_c$, including cosmological redshifting and time
dilation. We assume recoverable phase coherence over
$T_{\rm obs}=4\,\mathrm{yr}$ for AI-km, AEDGE and LISA, and
$1\,\mathrm{yr}$ for the 3G benchmark (ET-D PSD).
For AI-km, we use the effective phase-noise amplitude
$\delta\phi_{\rm eff}=3.43\times10^{-6}\,
\mathrm{rad}/\sqrt{\mathrm{Hz}}$ defined above.
For the atom interferometers, the configuration maximises the
single-source SNR within the scanned configurations at each
observed frequency.

For each field, the white contours describe the same intrinsic
source relation in every detector panel: at fixed $\chi_i$,
$\mu_\star\propto M_{\rm BH,i}^{-1}$. Increasing the black-hole
mass therefore shifts the emission towards lower frequencies,
explaining the complementary detector coverage and the loss of
3G sensitivity towards the high-mass end. The figures give a
reference reach for the chosen cloud families, without establishing
boson-mass exclusions.

These findings can be used to assess searches for clouds around
known IMBH candidates. In particular, the IMBH candidate in
$\omega$~Centauri provides a nearby target independent of the
cosmological population models. We adopt $d=5.49\,\mathrm{kpc}$,
consistent with the kinematic distance
of Ref.~\cite{Haberle2025Distance}.
Fast-moving stars imply $M_{\rm BH}\gtrsim8200\,M_\odot$,
if bound to a central IMBH~\cite{Haberle2024}, while pulsar
data give $M_{\rm BH}<8\times10^4\,M_\odot$ at $90\%$
confidence~\cite{Bernadich:2026kdk}.
The IMBH interpretation remains debated: a combined
stellar-kinematic and pulsar-timing analysis instead favours
an extended remnant population and finds
$M_{\rm BH}<6000\,M_\odot$ at $3\sigma$
\cite{Banares-Hernandez:2015kft}.

Assuming that $\omega$~Centauri hosts an IMBH, the criterion
$\rho\geq8$ must be evaluated at $D_c=d$ and $z\simeq0$
for the chosen source parameters and cloud age.
A cosmological reach exceeding $d$ is insufficient: redshift can
move distant emission into a detector band that does not contain
the local signal. 

The forecasts retain the sky- and
orientation-averaged response and do not establish a lower bound
on the candidate's initial spin.As an illustrative local benchmark, we take
$M_{\rm BH,i}=8200\,M_\odot$, $\chi_i=0.9$, and an elapsed
time $t_{\rm age}=12\,\mathrm{Gyr}$ since cloud growth began,
with no subsequent regeneration. We set
$a_0=t_{\rm age}-t_{\rm sat}$ and retain only clouds with
$t_{\rm sat}\leq t_{\rm age}$.\footnote{For these benchmarks,
$t_{\rm sat}$ uses the numerical initial superradiant growth
rate from \textsc{SuperRad}~\cite{Siemonsen:2022yyf}, with the
same saturation and GW-depletion prescriptions as above.}
Using the observing times above, fixed configurations
$(Q,T)=(1,7\,\mathrm{s})$ for AI-km and
$(1,5\,\mathrm{s})$ for AEDGE, and the adopted AEDGE response over $10^{-4}$--$10\,\mathrm{Hz}$, the maximum
SNRs are approximately
$(30,40,1.9,0.66)$ for scalars and
$(46,680,28,7\times10^{-4})$ for vectors, in the order
AI-km, AEDGE, LISA and 3G. Each value is maximised separately
over $\mu$ and therefore need not correspond to the same
boson mass. These are conditional benchmarks for isolated,
GW-driven depletion; the assumed elapsed time is not inferred
from the cluster age.
Moreover, a cloud need not be newly saturated today:
prior emission reduces its power, higher-mode growth can terminate
scalar-cloud emission~\cite{Zhu:2020tht}, and self-interactions or
environmental perturbations can alter its evolution
\cite{Baryakhtar:2020gao,Baumann:2018vus}.
The proximity of the candidate motivates searches for emission
below the saturation level, but the detectable degree of depletion
depends on the source parameters and detector.
A detailed treatment of these evolutionary scenarios lies beyond
the scope of this work.
    
%%%%%%%%%%%%%%%%%%%%%%%%%%%%%%%%%%%%%%%%%%%%%%%%%%%%%%%%%%%%%%%%
\section{\label{discuss}Discussion and Outlook}
%%%%%%%%%%%%%%%%%%%%%%%%%%%%%%%%%%%%%%%%%%%%%%%%%%%%%%%%%%%%%%%%

Black-hole superradiance has become a standard tool to search for ultralight bosons, whether or not they make up the DM. A key phenomenon behind this is the emission of GWs by the boson cloud, at frequencies set by the boson mass $m_b=\mu/c^2$, cf.~Eq.~\eqref{eq:SRfreq}. Each frequency band therefore probes both a window of boson masses and a population of black holes. This has been used to forecast the reach of LISA in the millihertz band~\cite{Brito:2017zvb,BritoEtAl2017PRL,GiannakoudiEtAl2026,CardosoEtAl2018} and of LVK, ET and Cosmic Explorer in the 100\,Hz band~\cite{Arvanitaki:2010sy,Brito:2017zvb,BritoEtAl2017PRL,Ellis:2026gwt,Yuan:2021ebu,Arvanitaki:2014wva,Arvanitaki:2016qwi,Baryakhtar:2017ngi,Baryakhtar:2020gao,Tsukada:2020lgt,Isi:2018pzk,YuanJiangHuang2022}, and LIGO--Virgo--KAGRA data already disfavour parts of the range between $\sim10^{-14}$ and $\sim3\times10^{-12}$\,eV, through searches for a stochastic background~\cite{TsukadaEtAl2019,YuanJiangHuang2022,Tsukada:2020lgt} and for continuous signals~\cite{PalombaEtAl2019, SunBritoIsi2020,LVK2022BosonClouds,LIGOScientific:2026hex} and through the spins of merging black holes~\cite{NgEtAl2021, Aswathi:2025nxa, LIGOScientific:2025brd,LIGOScientific:2026hex}. The decihertz band, however, had not been explored in detail.

The ultralight boson in this work is either a massive scalar or a massive vector, which have similar phenomenology, but with distinct time scales. Because the masses of the boson and of the superradiant black hole are related ($\alpha\sim\mathcal{O}(0.1)$ for an efficient process, with $\alpha$ defined in Eq.~\eqref{eq:alpha}), such forecasts need not only the sensitivity curves of the detectors but also astrophysical models for black-hole populations of different masses. The present work fills a double gap. First, we have clarified the reach for decihertz GWs of detectors based on atom interferometers (peaking at black-hole masses in the IMBH range, $\sim10^3$--$10^4\,M_\odot$, but also sensitive to SMBHs, complementing LISA searches). Second, we have included, to our knowledge for the first time in this context, a population of IMBHs formed in dense star clusters, and found that it is also relevant for searches with LVK and 3G detectors.

For the IMBH population, we provided different astrophysical models, depending on how efficiently IMBHs form in clusters and on their spin distribution. The IMBHs form by runaway stellar collisions in young dense clusters, with their birth rate and remnant masses tied to cluster simulations. The cluster-size normalisation is either fixed, $f_h=0.125$, or redshift dependent, $f_h(z)=0.125-0.01125\min(z,10)$; the latter makes high-redshift clusters more compact and raises the largest IMBH masses from $\approx4\times10^3$ to $\approx10^4\,M_\odot$. As for the other populations, the initial spins are uniform on $[0,1]$ in our fiducial model, and on $[0.5,1]$ and $[0,0.5]$ in the optimistic and pessimistic ones.

We have calculated the stochastic background (Fig.~\ref{fig:results}) and the number of individually resolvable sources (Fig.~\ref{fig:det_counts}) from scalar and vector boson clouds around stellar-mass, intermediate-mass, and supermassive black holes. At each boson mass, we sum the three contributions before evaluating
the signal-to-noise ratio against each detector's noise spectrum.
Figure~\ref{fig:combined} compares the peaks of these summed spectra
with sensitivity curves constructed from representative spectral shapes.

Three results stand out. First, the detectors cover the boson-mass range almost continuously. For our reference population model, LISA and AEDGE
together cover the scalar background from $10^{-17}$ to about
$8\times10^{-16}\,\mathrm{eV}$, and ET covers it from about
$4\times10^{-15}$ to $10^{-12}\,\mathrm{eV}$. Between these ranges
the signal-to-noise ratio falls below unity for all five detectors. For vectors, at least one detector reaches a signal-to-noise ratio above three at every sampled boson mass from $10^{-17}$ to
$10^{-12}\,\mathrm{eV}$. The higher-mass portion of this sensitivity range overlaps existing black-hole-spin exclusions and is therefore presented as conditional signal predictions.

Second, as the boson mass increases, the dominant contribution at the peak of the stochastic background shifts from SMBHs to IMBHs and then to stellar-mass black holes. In our reference population model, IMBHs dominate over $\mu\simeq2\times10^{-15}$ -$10^{-13}\,\mathrm{eV}$ for scalars and $4\times10^{-16}$--$2\times10^{-14}\,\mathrm{eV}$ for vectors. At $\mu=10^{-15}\,\mathrm{eV}$, for example, the scalar background peaks near $0.47\,\mathrm{Hz}$ and is dominated by SMBHs. For a vector of the same mass, IMBHs instead produce a peak of $\Omega_{\rm GW}\simeq2\times10^{-9}$ near $0.2\,\mathrm{Hz}$. The full vector spectrum gives signal-to-noise ratios of about $100$ for AEDGE, $4$ for AI-km and $0.2$ for LISA. IMBHs thus bring the vector background within reach of decihertz detectors at a mass where the scalar background falls below threshold. The prominence
of this vector peak depends on how efficiently IMBHs form in clusters denser than those simulated by FROST.

Third, individual clouds offer a complementary handle: in coherent searches with the adopted noise models, LISA and AEDGE have of order $10^4$ clouds above the isolated-source sensitivity threshold at $10^{-17}$ and $10^{-16}$\,eV for both fields, and a kilometre-scale atom interferometer a few to ten (Fig.~\ref{fig:det_counts}). The one-year ET-D benchmark yields order $10^6$ resolvable scalar clouds around IMBHs at boson masses of a few $10^{-14}$\,eV; these counts assume recoverable phase coherence and neglect confusion from overlapping cloud signals.

For the proposed IMBH in $\omega$~Centauri, the reach for a newly saturated scalar cloud provides a reference against which to test a cloud of specified age at the cluster distance (see Fig.~\ref{fig:oc_horizons} for the reach of different detectors to individual sources). We also provide some illustrative local SNR benchmarks.

These are conditional forecasts. The vector IMBH background at $10^{-15}$\,eV changes by an order of magnitude or more when the cluster size, $f_h$, is halved or doubled. The spin distribution remains the main uncertainty for all three populations. The resolvable counts assume coherent searches, an idealisation for all-sky searches with ground-based detectors: with semicoherent methods the peak counts would drop to $\sim10^2$--$10^4$ for a third-generation detector and to at most a few tens for LVK. A null result would therefore constrain the boson mass jointly with the abundance and spins of IMBHs, rather than furnish a population-independent bound. The natural next steps are a search-level treatment of frequency drift and source confusion, the higher superradiant levels, and a redshift-dependent supermassive population.

Nothing in our calculation is specific to a given instrument: the same spectra apply to laser interferometers in space such as DECIGO~\cite{Kawamura:2020pcg}, BBO~\cite{Crowder:2005nr}, TianGO~\cite{Kuns:2019upi}, the Decihertz Observatories~\cite{Sedda:2019uro} and IndIGO-D~\cite{Sharma:2026tff}, and to lunar detectors~\cite{Jani:2025uaz} (see Ref.~\cite{Berti:2026riu} for an overview). A signal in this band would be at once evidence for a new particle, a measurement of its spin and a window on IMBHs formed in dense clusters. Superradiance thus gives all of these detectors a target for which their band is uniquely placed: there, the search for new light particles and the hunt for intermediate-mass black holes become part of the same measurement.

Before closing, it is important to remark that recent work has claimed that superradiant bosons may not be 
as loud in GWs as we are assuming \cite{Cheng:2026dsq,Boskovic:2026boh,Foster:2026nuz}. The case of scalar fields seems particularly 
affected \cite{Boskovic:2026boh,Foster:2026nuz}, while our predictions for vectors may be more robust (given the faster rate of the GW emission, cf. Eq.~\eqref{eq:vector_growth_rate}. Given the fluid status of these claims, we defer their impact to future work. The conclusions we can reach today are that the vector case may most likely survive without much change, while the numbers that we find for scalar clouds are in some cases loud enough to be optimistic about the existence of a signal, even after the quenches of the signal recently derived (cf. Fig.~\ref{fig:results} and Fig.~\ref{fig:det_counts}). We leave these studies for future work. 

%%%%%%%%%%%%%%%%%%%%%%%%%%%%%%%%%%%%%%%%%%%%%%%%%%%%%%%%%%%%%%%%
\begin{acknowledgments}
%%%%%%%%%%%%%%%%%%%%%%%%%%%%%%%%%%%%%%%%%%%%%%%%%%%%%%%%%%%%%%%%
We thank Richard Brito, William East, Antti Rantala, and Chen Yuan for useful comments. D-P.G. expresses his deep gratitude to his Gurudev for his invaluable guidance in the project.
This publication is part of the R\&D\&i project PID2023-146686NB-C31 funded by MICIU/AEI/10.13039/501100011033/ and by ERDF/EU.
IFAE is partially funded by the CERCA program of the Generalitat de Catalunya.
This work is supported by ERC grant ERC-2024-SYG 101167211 funded by the European Union. Views and opinions expressed are however those of the author(s) only and do not necessarily reflect those of the European Union or the European Research Council Executive Agency. Neither the European Union nor the granting authority can be held responsible for them.
D.B.\ acknowledges financial support from the Spanish Ministry of Science and Innovation (MICINN) through the Spanish State Research Agency, under Severo Ochoa Centres of Excellence Programme 2025-2029 (CEX2024001441-S). 
D-P.G.\ acknowledges support from a King’s College London NMES Faculty Studentship. 
C.M.\ is supported by the Science and Technology Facilities Council (STFC).
Data access statement: All theoretical derivations are available within the paper. 
\end{acknowledgments}

\appendix

\section{The IMBH fit coefficients}\label{app:fimbh}

The coefficients for eq \eqref{eq:MBHMcl} with $A(Z) = A_1 \log_{10}(Z/Z_\odot) + A_2$ and $B(Z), C(Z)$ defined analogously, are taken from \cite{Rantala2026} and given in Table \ref{tab:coeffs}. We also define $\log_{10} \frac{\S(Z)}{M_\odot \rm pc^{-2}} = \S_1 \log_{10} (Z/Z_\odot)+ \S_2$. 

\begin{table}[h]
  \centering
  \begin{tabular}{cccc}
    \toprule
    Coeff. & $Z/Z_\odot < 0.126$ & $0.126 \le Z/Z_\odot < 0.398$ & $Z/Z_\odot > 0.398$ \\
    \midrule
    $A_1$      & $-1790.07$  & $+9707.84$   & $+1147.68$ \\
    $A_2$      & $-7392.65$  & $+2627.71$   & $-721.18$  \\
    $B_1$      & $+162.46$   & $-1015.72$   & $-166.92$  \\
    $B_2$      & $+829.42$   & $-211.38$    & $+126.15$  \\
    $C_1$      & $+4734.11$  & $-23585.20$  & $-2002.25$ \\
    $C_2$      & $+16556.82$ & $-7814.04$   & $+471.59$  \\
    $\Sigma_1$ & $+0.0386$   & $+0.91$      & $+0.91$    \\
    $\Sigma_2$ & $+4.53$     & $+5.22$      & $+5.22$    \\
    \bottomrule
  \end{tabular}
  \caption{Coefficients after modelling $ L(Z) = L_1 \log_{10} \left(\frac{Z}{Z_\odot} \right) + L_2$ and $L$ being the placeholder for $A,B,C,$ and $\log_{10} \frac{\S_{\rm crit}}{M_\odot \rm pc^{-2}}$.}
  \label{tab:coeffs}
\end{table}

We fit the IMBH formation probability to the isolated-cluster data
supplied by A.~Rantala for Fig.~3 of Ref.~\cite{Rantala2026}.
The grid covers five surface densities and nine metallicities
($0.01\leq Z/Z_\odot\leq1$) at $M_{\rm cl}=1.5\times10^5\,M_\odot$.
Each grid point has ten realisations. A success is a collisional
runaway that produces a black hole with $M_{\rm BH}>300\,M_\odot$
and leaves it bound to the cluster at $7.5\,{\rm Myr}$.

We set $f_{\rm IMBH}=0$ for $\Sigma_h<3\times10^4\,M_\odot\,{\rm pc}^{-2}$,
consistent with the absence of successes in the two lowest-density
series. We fit the product of the density and
metallicity logistic factors in the main text by maximising the
joint binomial likelihood for the remaining 27 counts, at
$\Sigma_h=(6.34,13.66,29.43)\times10^4\,M_\odot\,{\rm pc}^{-2}$.
Table~\ref{tab:imbh_formation_parameters} gives the fitted parameters.
At fixed $\Sigma_h$, the metallicity factor falls from $0.9$ to $0.1$
over $2d_Z\log_{10}9=0.0842$ dex, compared with the $0.25$-dex grid
spacing. Across the 27 fitted fractions, the rms residual is $0.079$
and the largest absolute residual is $0.154$.

\begin{table}[htb]
\caption{Binomial-fit parameters of $f_{\rm IMBH}$. We define
$\Sigma_0=1\,M_\odot\,{\rm pc}^{-2}$ and write
$Z_{50}/Z_\odot=A(\Sigma_h/\Sigma_0)^k$.}
\label{tab:imbh_formation_parameters}
\centering
\begin{tabular}{@{}lll@{}}
\hline\hline
Parameter & Value & Meaning \\
\hline
$f_{\max}$ & $0.928855$ & Dense, metal-poor limit \\
$\Sigma_{50}/\Sigma_0$ & $8.02334\times10^4$ & Density midpoint \\
$d_\Sigma$ & $0.229305$ & Width in $\ln\Sigma_h$ \\
$d_Z$ & $0.0441124$ & Width in $\ln Z$ \\
$A$ & $9.83229\times10^{-9}$ & Normalisation of $Z_{50}$ \\
$k$ & $1.45812$ & Density exponent of $Z_{50}$ \\
\hline\hline
\end{tabular}
\end{table}

\section{The fitted coefficients \label{ApFit}}

For the scalars, our compact fit $F_{\mathrm{Kerr}}^{211}(\alpha_f)
=\alpha_f^{14}\exp[\sum_{k=0}^{8}c_k T_k(x)]$,
where $x=(\alpha_f-0.325)/0.125$, with coefficients given in Table \ref{tab:kerr-fit-coefficients} reproduces the interpolated
\texttt{SuperRad} power to within approximately $2.6\%$
on the sampled validation grid over $0.2\leq\alpha_f\leq0.45$. This is an error in representing the adopted numerical
model, rather than an estimate of its physical uncertainty.
We restrict this prescription to $\alpha_f\leq0.45$.
\begin{table}[h]
\centering
\begin{tabular}{lr}
\hline\hline
Coefficient & Fitted value \\
\hline
$c_0$ & $-6.382$ \\
$c_1$ & $-0.9305$ \\
$c_2$ & $\phantom{-}0.5204$ \\
$c_3$ & $\phantom{-}0.3742$ \\
$c_4$ & $-0.01021$ \\
$c_5$ & $-0.1153$ \\
$c_6$ & $-0.03726$ \\
$c_7$ & $\phantom{-}0.02014$ \\
$c_8$ & $\phantom{-}0.02844$ \\
\hline\hline
\end{tabular}
\caption{Coefficients of the Chebyshev fit
to the Kerr $211$ gravitational-wave power.
Coefficients are displayed to four significant figures.}
\label{tab:kerr-fit-coefficients}
\end{table}

For the vectors, the lower branch of equation \eqref{eq:vector_kerr_fit} is the numerically calibrated small-coupling
prescription of \textsc{SuperRad}; our Chebyshev fit reproduces
its interpolated numerical power to within approximately $2\%$
over $0.17\leq\alpha_f\leq0.5$. This agreement quantifies the
fit error, rather than the physical uncertainty of the model.

\begin{table}[t]
\centering
\begin{tabular}{c r r}
\hline\hline
$k$ & $b_k$ & $d_k$ \\
\hline
0 & $23.6070141940$  & $ 0.418951762799$ \\
1 & $-115.398015735$ & $-2.461271783520$ \\
2 & $222.729191100$  & $-0.531724795869$ \\
3 & ---             & $ 0.057429690040$ \\
4 & ---             & $ 0.073010868995$ \\
5 & ---             & $ 0.025120474913$ \\
6 & ---             & $ 0.005364825887$ \\
\hline\hline
\end{tabular}
\caption{
Coefficients of the vector gravitational-wave power prescription
in Eq.~\eqref{eq:vector_kerr_fit}.
The $b_k$ specify the small-coupling branch adopted from
\textsc{SuperRad}~\cite{Siemonsen:2022yyf}, while the $d_k$
specify our sixth-degree Chebyshev fit, with
$x=(\alpha_f-0.335)/0.165$.
Over $0.17\leq\alpha_f\leq0.5$, the maximum relative discrepancy
from the interpolated \textsc{SuperRad} power is approximately
$1.97\%$ on the validation grid. This measures the numerical
fit error, rather than the physical uncertainty of the model.
}
\label{tab:vector_power_coefficients}
\end{table}

\section{From boson mass to observed peak frequency}
\label{app:mass_peak}

For each boson rest energy $\mu$, the signal in Fig.~\ref{fig:combined}
passes through the point
$(f_{\rm peak}(\mu),\Omega_{\rm GW}(f_{\rm peak}(\mu);\mu))$.
We find this point by summing the stellar-mass, intermediate-mass and
supermassive black-hole spectra at fixed $\mu$ and then locating the
maximum in frequency. We do this separately for each population model
used to construct the central curve and its band.

Let $\mathcal{P}_\mu(z)$ be the total GW power emitted per unit comoving
volume at redshift $z$. It includes the integral over the formation
times of the black holes whose clouds radiate at $z$. In the
monochromatic approximation used here, both fields emit at the
source-frame frequency $f_s=\mu/(\pi\hbar)$. The integral over
emission redshift then gives~\cite{Phinney:2001di}
\begin{equation}
\begin{aligned}
\Omega_{\rm GW}(f;\mu)
 &= \frac{f}{\rho_c c^2}
    \int_{z_{\min}}^{z_{\max}}\! dz\,
    \frac{\mathcal{P}_\mu(z)\,
          \delta_{\rm D}\!\bigl((1+z)f-f_s\bigr)}
         {(1+z)H(z)}
\\
 &= \left.\frac{\mathcal{P}_\mu(z)}
              {\rho_c c^2(1+z)H(z)}\right|_{z=z_e}.
\end{aligned}
\label{eq:map}
\end{equation}
The second line applies for $z_e$ in the modelled redshift range. Outside that range the integral vanishes.

Let $z_{\rm eff}$ be the emission redshift at which
$\mathcal{P}_\mu(z)/[(1+z)H(z)]$ is largest. The observed peak is
\begin{equation}
  f_{\rm peak}(\mu)=\frac{f_s}{1+z_{\rm eff}}.
  \label{eq:fpeak}
\end{equation}

Table~\ref{tab:fpeak} gives the sampled peaks for each field and
cluster-size prescription. In Fig.~\ref{fig:combined}, the two scalar
panels share the fixed-$f_h$ mass ticks. For example, at
$\mu=10^{-13}\,\mathrm{eV}$ the scalar tick lies at $16.3\,\mathrm{Hz}$
in both panels, while the evolving-model signal peaks at $20.3\,\mathrm{Hz}$.
Each vector panel uses its own mass ticks. At
$\mu=10^{-14}\,\mathrm{eV}$ the tick lies at $1.93\,\mathrm{Hz}$
for fixed $f_h$ and $1.83\,\mathrm{Hz}$ for evolving $f_h$.

\begin{table}[t]
\centering
\caption{Source-frame annihilation frequency $f_s$ and observed peak
frequencies of the summed background, in Hz, on the signal grid used
for Fig.~\ref{fig:combined}. We use the power-law SMBH mass function
and $\chi_i\sim\mathcal{U}(0,1)$. Fixed and Evolving denote
$f_h=0.125$ and $f_h(z_{\rm form})$, respectively, where
$z_{\rm form}$ is the cluster formation redshift. The highest sampled
frequency is $f_s/(1+z_{\min})\simeq0.978f_s$, with
$z_{\min}\simeq0.022$.}
\label{tab:fpeak}
\begingroup
\small
\setlength{\tabcolsep}{2.5pt}
\begin{tabular}{@{}rrrrrr@{}}
\hline\hline
 & & \multicolumn{2}{c}{Scalar $f_{\rm peak}$}
   & \multicolumn{2}{c}{Vector $f_{\rm peak}$} \\
\cline{3-4}\cline{5-6}
$\log_{10}(\mu/\mathrm{eV})$ & $f_s$ & Fixed & Evolving & Fixed & Evolving \\
\hline
$-17$   & 0.00484 & 0.00473 & 0.00473 & 0.00473 & 0.00473 \\
$-16.5$ & 0.0153  & 0.0150  & 0.0150  & 0.0150  & 0.0150  \\
$-16$   & 0.0484  & 0.0473  & 0.0473  & 0.0473  & 0.0473  \\
$-15.5$ & 0.153   & 0.150   & 0.150   & 0.150   & 0.150   \\
$-15$   & 0.484   & 0.473   & 0.473   & 0.193   & 0.193   \\
$-14.5$ & 1.53    & 1.50    & 1.50    & 0.610   & 0.610   \\
$-14$   & 4.84    & 1.93    & 1.93    & 1.93    & 1.83    \\
$-13.5$ & 15.3    & 6.10    & 6.10    & 15.0    & 15.0    \\
$-13$   & 48.4    & 16.3    & 20.3    & 21.3    & 21.3    \\
$-12.5$ & 153     & 70.5    & 70.5    & 70.5    & 70.5    \\
$-12$   & 484     & 243     & 243     & 243     & 243     \\
\hline\hline
\end{tabular}
\endgroup
\end{table}

\begin{figure*}[t]
    \centering
    \includegraphics[width=\textwidth]
        {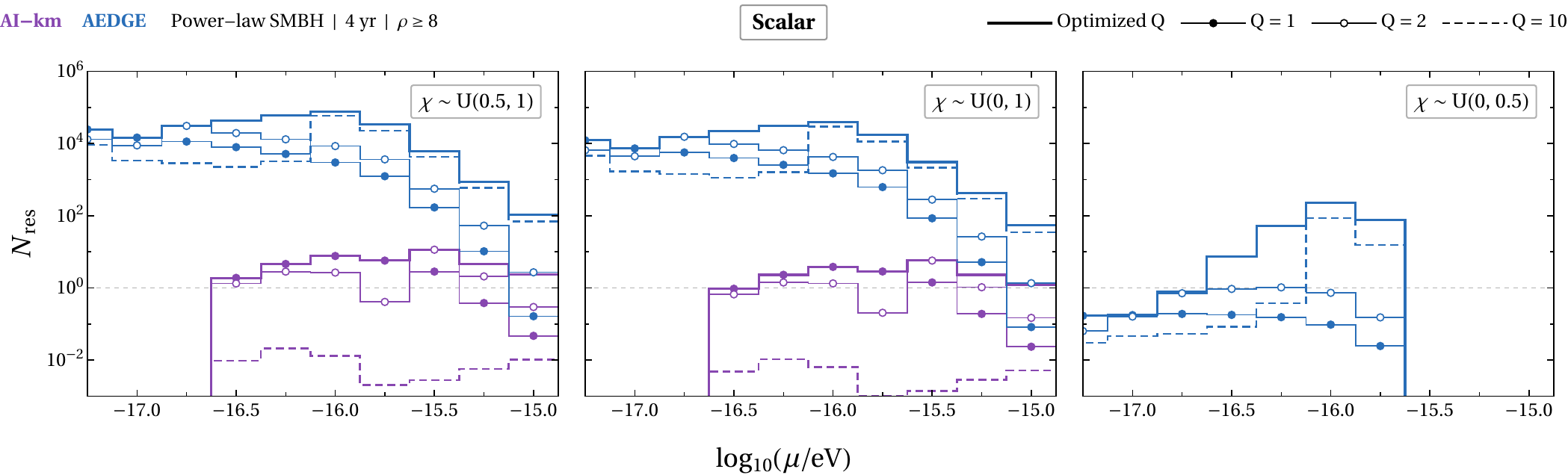}
    \par\vspace{2mm}
    \includegraphics[width=\textwidth]
        {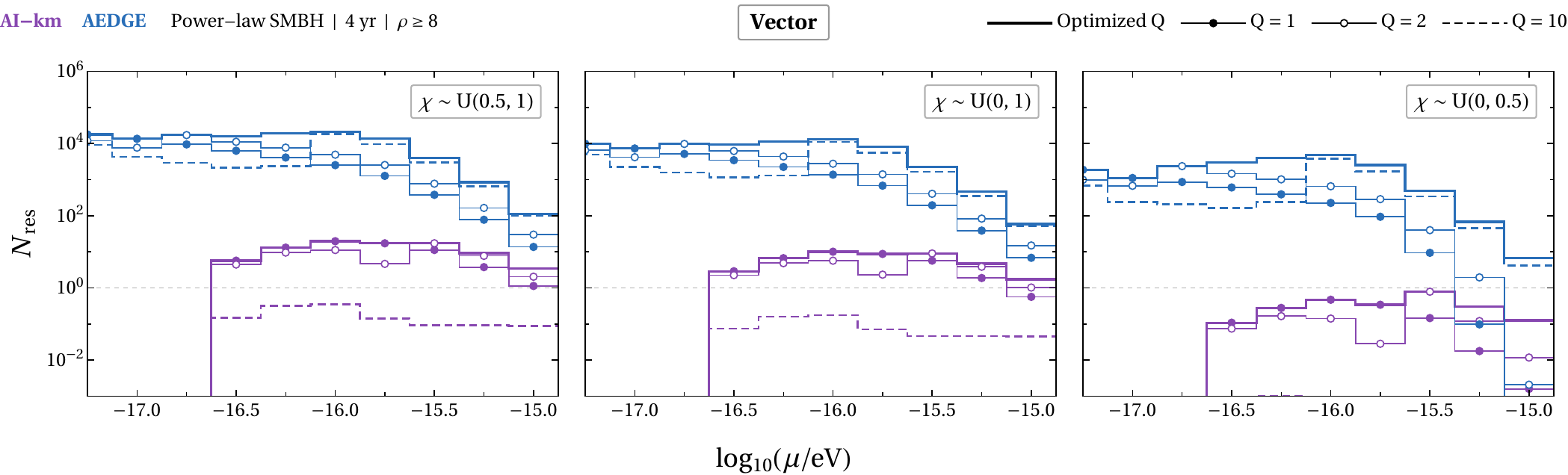}
    \caption{
    Dependence of the expected number of individually resolvable
    clouds on the resonance parameter $Q$, for scalar
    (top) and vector (bottom) fields.
    AI-km is shown in purple and AEDGE in blue, using the
    power-law SMBH mass function, four years of coherent
    observation and $\rho\geq8$.
    From left to right, the initial spins follow
    $\mathcal{U}(0.5,1)$, $\mathcal{U}(0,1)$ and
    $\mathcal{U}(0,0.5)$.
    Solid curves without markers show the optimised results;
    filled circles, open circles and dashed curves denote
    fixed $Q=1$, $Q=2$ and $Q=10$, respectively.
    The horizontal grey line marks $N_{\rm res}=1$.
    Counts below $10^{-3}$ are outside the displayed range.
    }
    \label{fig:Q_comparison}
\end{figure*}

\section{Dependence on the resonance parameter}
\label{app:Q_dependence}

To assess the importance of optimising the resonance parameter
$Q$, we compare the optimised AI-km and AEDGE forecasts with
scans at fixed $Q=1,2,10$. We adopt the power-law SMBH mass
function and the three initial-spin distributions used in the
main analysis, with a coherent observing time of four years and
a detection threshold $\rho_\star=8$. The remaining configuration
parameters, $T$ and $n$, are chosen within the same instrumental
constraints as in the main analysis. Each boson mass therefore
corresponds to a separate choice of detector configuration.

Figure~\ref{fig:Q_comparison} shows that the preferred $Q$
depends on both the detector and the boson mass. For AI-km,
$Q=1$ closely follows the optimised result at lower masses,
while larger values become advantageous towards the upper end
of the mass range. A fixed $Q=10$ strongly suppresses the
predicted counts: even for $\chi\sim\mathcal{U}(0.5,1)$, its
maximum yield is only $N_{\rm res}\simeq0.02$ for scalars and
$0.35$ for vectors.

For AEDGE, optimising $Q$ produces substantial gains around
$\mu=10^{-16}\,\mathrm{eV}$. At this mass, for
$\chi\sim\mathcal{U}(0.5,1)$, the scalar count increases from
$N_{\rm res}\simeq3.0\times10^3$ at $Q=1$ to
$7.7\times10^4$ after optimisation, a factor of approximately
$26$. The corresponding vector count increases from
$2.5\times10^3$ to $2.1\times10^4$, a factor of approximately
$8.4$. Although $Q=10$ recovers much of this improvement near
that mass, it performs substantially worse at lower masses.
These results support selecting $Q$ together with the other
configuration parameters for each assumed boson mass and
population model.

\bibliography{references}

@PREAMBLE{
 "\providecommand{\noopsort}[1]{}"
 # "\providecommand{\singleletter}[1]{#1}%"
}

@article{Siemonsen:2022yyf,
    author = "Siemonsen, Nils and May, Taillte and East, William E.",
    title = "{Modeling the black hole superradiance gravitational waveform}",
    eprint = "2211.03845",
    archivePrefix = "arXiv",
    primaryClass = "gr-qc",
    doi = "10.1103/PhysRevD.107.104003",
    journal = "Phys. Rev. D",
    volume = "107",
    number = "10",
    pages = "104003",
    year = "2023"
}

@article{Yoshino:2013ofa,
    author = "Yoshino, Hirotaka and Kodama, Hideo",
    title = "{Gravitational radiation from an axion cloud around a black hole: Superradiant phase}",
    eprint = "1312.2326",
    archivePrefix = "arXiv",
    primaryClass = "gr-qc",
    reportNumber = "KEK-TH-1694",
    doi = "10.1093/ptep/ptu029",
    journal = "PTEP",
    volume = "2014",
    pages = "043E02",
    year = "2014"
}

@article{Brito:2017zvb,
    author = "Brito, Richard and Ghosh, Shrobana and Barausse, Enrico and Berti, Emanuele and Cardoso, Vitor and Dvorkin, Irina and Klein, Antoine and Pani, Paolo",
    title = "{Gravitational wave searches for ultralight bosons with LIGO and LISA}",
    eprint = "1706.06311",
    archivePrefix = "arXiv",
    primaryClass = "gr-qc",
    doi = "10.1103/PhysRevD.96.064050",
    journal = "Phys. Rev. D",
    volume = "96",
    number = "6",
    pages = "064050",
    year = "2017"
}

@article{Zhu:2020tht,
    author = "Zhu, Sylvia J. and Baryakhtar, Masha and Papa, Maria Alessandra and Tsuna, Daichi and Kawanaka, Norita and Eggenstein, Heinz-Bernd",
    title = "{Characterizing the continuous gravitational-wave signal from boson clouds around Galactic isolated black holes}",
    eprint = "2003.03359",
    archivePrefix = "arXiv",
    primaryClass = "gr-qc",
    doi = "10.1103/PhysRevD.102.063020",
    journal = "Phys. Rev. D",
    volume = "102",
    number = "6",
    pages = "063020",
    year = "2020"
}

@article{Baryakhtar:2020gao,
    author = "Baryakhtar, Masha and Galanis, Marios and Lasenby, Robert and Simon, Olivier",
    title = "{Black Hole Superradiance of Self-Interacting Scalar Fields}",
    eprint = "2011.11646",
    archivePrefix = "arXiv",
    primaryClass = "hep-ph",
    doi = "10.1103/PhysRevD.103.095019",
    journal = "Phys. Rev. D",
    volume = "103",
    number = "9",
    pages = "095019",
    year = "2021"
}

@article{Baumann:2018vus,
    author = "Baumann, Daniel and Chia, Horng Sheng and Porto, Rafael A.",
    title = "{Probing Ultralight Bosons with Binary Black Holes}",
    eprint = "1804.03208",
    archivePrefix = "arXiv",
    primaryClass = "gr-qc",
    reportNumber = "DESY-18-060, DESY 18-060",
    doi = "10.1103/PhysRevD.99.044001",
    journal = "Phys. Rev. D",
    volume = "99",
    number = "4",
    pages = "044001",
    year = "2019"
}

@article{Baryakhtar:2017ngi,
    author = "Baryakhtar, Masha and Lasenby, Robert and Teo, Mae",
    title = "{Black hole superradiance signatures of ultralight vectors}",
    eprint = "1704.05081",
    archivePrefix = "arXiv",
    primaryClass = "hep-ph",
    doi = "10.1103/PhysRevD.96.035019",
    journal = "Phys. Rev. D",
    volume = "96",
    number = "3",
    pages = "035019",
    year = "2017"
}

@article{Baumann:2019eav,
    author = "Baumann, Daniel and Chia, Horng Sheng and Stout, John and ter Haar, Lotte",
    title = "{The Spectra of Gravitational Atoms}",
    eprint = "1908.10370",
    archivePrefix = "arXiv",
    primaryClass = "gr-qc",
    doi = "10.1088/1475-7516/2019/12/006",
    journal = "JCAP",
    volume = "12",
    pages = "006",
    year = "2019"
}

@article{Aswathi:2025nxa,
    author = "Aswathi, P. S. and East, William E. and Siemonsen, Nils and Sun, Ling and Jones, Dana",
    title = "{Ultralight boson constraints from gravitational wave observations of spinning binary black holes}",
    eprint = "2507.20979",
    archivePrefix = "arXiv",
    primaryClass = "gr-qc",
    doi = "10.1103/n5hr-zljn",
    journal = "Phys. Rev. D",
    volume = "112",
    number = "12",
    pages = "123048",
    year = "2025"
}

@article{LIGOScientific:2025brd,
    author = "Abac, A. G. and others",
    collaboration = "LIGO Scientific, Virgo, KAGRA",
    title = "{GW241011 and GW241110: Exploring Binary Formation and Fundamental Physics with Asymmetric, High-spin Black Hole Coalescences}",
    eprint = "2510.26931",
    archivePrefix = "arXiv",
    primaryClass = "astro-ph.HE",
    reportNumber = "LIGO-P2500402",
    doi = "10.3847/2041-8213/ae0d54",
    journal = "Astrophys. J. Lett.",
    volume = "993",
    number = "1",
    pages = "L21",
    year = "2025"
}

@article{Thrane:2013oya,
    author = "Thrane, Eric and Romano, Joseph D.",
    title = "{Sensitivity curves for searches for gravitational-wave backgrounds}",
    eprint = "1310.5300",
    archivePrefix = "arXiv",
    primaryClass = "astro-ph.IM",
    doi = "10.1103/PhysRevD.88.124032",
    journal = "Phys. Rev. D",
    volume = "88",
    number = "12",
    pages = "124032",
    year = "2013"
}

@article{Schmitz:2020syl,
    author = "Schmitz, Kai",
    title = "{New Sensitivity Curves for Gravitational-Wave Signals from Cosmological Phase Transitions}",
    eprint = "2002.04615",
    archivePrefix = "arXiv",
    primaryClass = "hep-ph",
    reportNumber = "CERN-TH-2020-018",
    doi = "10.1007/JHEP01(2021)097",
    journal = "JHEP",
    volume = "01",
    pages = "097",
    year = "2021"
}

@article{Arvanitaki:2014wva,
    author = "Arvanitaki, Asimina and Baryakhtar, Masha and Huang, Xinlu",
    title = "{Discovering the QCD Axion with Black Holes and Gravitational Waves}",
    eprint = "1411.2263",
    archivePrefix = "arXiv",
    primaryClass = "hep-ph",
    doi = "10.1103/PhysRevD.91.084011",
    journal = "Phys. Rev. D",
    volume = "91",
    number = "8",
    pages = "084011",
    year = "2015"
}

@article{Yuan:2021ebu,
    author = "Yuan, Chen and Brito, Richard and Cardoso, Vitor",
    title = "{Probing ultralight dark matter with future ground-based gravitational-wave detectors}",
    eprint = "2106.00021",
    archivePrefix = "arXiv",
    primaryClass = "gr-qc",
    doi = "10.1103/PhysRevD.104.044011",
    journal = "Phys. Rev. D",
    volume = "104",
    number = "4",
    pages = "044011",
    year = "2021"
}

@article{Berti:2026riu,
    author = "Berti, Emanuele and others",
    title = "{deci-Hz Gravitational Wave Observations on the Moon and Beyond}",
    eprint = "2602.05923",
    archivePrefix = "arXiv",
    primaryClass = "gr-qc",
    month = "2",
    year = "2026",
    journal =""
}

@article{Jani:2025uaz,
    author = "Jani, Karan and others",
    title = "{Laser Interferometer Lunar Antenna (LILA): Advancing the U.S. Priorities in Gravitational-wave and Lunar Science}",
    eprint = "2508.11631",
    archivePrefix = "arXiv",
    primaryClass = "gr-qc",
    month = "8",
    year = "2025",
    journal =""
}

@article{Kuns:2019upi,
    author = "Kuns, Kevin A. and Yu, Hang and Chen, Yanbei and Adhikari, Rana X.",
    title = "{Astrophysics and cosmology with a decihertz gravitational-wave detector: TianGO}",
    eprint = "1908.06004",
    archivePrefix = "arXiv",
    primaryClass = "gr-qc",
    doi = "10.1103/PhysRevD.102.043001",
    journal = "Phys. Rev. D",
    volume = "102",
    number = "4",
    pages = "043001",
    year = "2020"
}

@article{Crowder:2005nr,
    author = "Crowder, Jeff and Cornish, Neil J.",
    title = "{Beyond LISA: Exploring future gravitational wave missions}",
    eprint = "gr-qc/0506015",
    archivePrefix = "arXiv",
    doi = "10.1103/PhysRevD.72.083005",
    journal = "Phys. Rev. D",
    volume = "72",
    pages = "083005",
    year = "2005"
}

@article{Kawamura:2020pcg,
    author = "Kawamura, Seiji and others",
    title = "{Current status of space gravitational wave antenna DECIGO and B-DECIGO}",
    eprint = "2006.13545",
    archivePrefix = "arXiv",
    primaryClass = "gr-qc",
    doi = "10.1093/ptep/ptab019",
    journal = "PTEP",
    volume = "2021",
    number = "5",
    pages = "05A105",
    year = "2021"
}

@article{Brito:2015oca,
    author = "Brito, Richard and Cardoso, Vitor and Pani, Paolo",
    title = "{Superradiance: New Frontiers in Black Hole Physics}",
    eprint = "1501.06570",
    archivePrefix = "arXiv",
    primaryClass = "gr-qc",
    doi = "10.1007/978-3-319-19000-6",
    journal = "Lect. Notes Phys.",
    volume = "906",
    pages = "pp.1--237",
    year = "2015"
}

@article{Badurina:2020qhz,
    author = "Badurina, L. and Bentine, E. and Blas, D. and Bongs, K. and Bortoletto, D. and others",
    title = "{AION: An Atom Interferometer Observatory and Network}",
    eprint = "1911.11755",
    archivePrefix = "arXiv",
    primaryClass = "astro-ph.CO",
    doi = "10.1088/1475-7516/2020/05/011",
    journal = "JCAP",
    volume = "05",
    pages = "011",
    year = "2020"
}

@article{Woosley2017PPISN,
    author        = {Woosley, S. E.},
    title         = {Pulsational Pair-Instability Supernovae},
    journal       = {Astrophys. J.},
    volume        = {836},
    number        = {2},
    pages         = {244},
    year          = {2017},
    doi           = {10.3847/1538-4357/836/2/244},
    eprint        = {1608.08939},
    archivePrefix = {arXiv},
    primaryClass  = {astro-ph.HE}
}

@article{Arvanitaki:2010sy,
    author = "Arvanitaki, Asimina and Dubovsky, Sergei",
    title = "{Exploring the String Axiverse with Precision Black Hole Physics}",
    eprint = "1004.3558",
    archivePrefix = "arXiv",
    primaryClass = "hep-th",
    doi = "10.1103/PhysRevD.83.044026",
    journal = "Phys. Rev. D",
    volume = "83",
    pages = "044026",
    year = "2011"
}

@article{Fryer:2011cx,
    author = "Fryer, Chris L. and Belczynski, Krzysztof and Wiktorowicz, Grzegorz and Dominik, Michal and Kalogera, Vicky and Holz, Daniel E.",
    title = "{Compact Remnant Mass Function: Dependence on the Explosion Mechanism and Metallicity}",
    eprint = "1110.1726",
    archivePrefix = "arXiv",
    primaryClass = "astro-ph.SR",
    reportNumber = "LA-UR-11-02622",
    doi = "10.1088/0004-637X/749/1/91",
    journal = "Astrophys. J.",
    volume = "749",
    pages = "91",
    year = "2012"
}

@article{Schaerer:2001jc,
    author = "Schaerer, Daniel",
    title = "{On the Properties of massive population III stars and metal-free stellar populations}",
    eprint = "astro-ph/0110697",
    archivePrefix = "arXiv",
    doi = "10.1051/0004-6361:20011619",
    journal = "Astron. Astrophys.",
    volume = "382",
    pages = "28--42",
    year = "2002"
}

@article{Belczynski:2016obo,
    author = "Belczynski, Krzysztof and Holz, Daniel E. and Bulik, Tomasz and O'Shaughnessy, Richard",
    title = "{The first gravitational-wave source from the isolated evolution of two stars in the 40--100 solar mass range}",
    eprint = "1602.04531",
    archivePrefix = "arXiv",
    primaryClass = "astro-ph.HE",
    doi = "10.1038/nature18322",
    journal = "Nature",
    volume = "534",
    pages = "512--515",
    year = "2016"
}

@article{GreeneStraderHo2020,
    author = "Greene, Jenny E. and Strader, Jay and Ho, Luis C.",
    title = "{Intermediate-Mass Black Holes}",
    eprint = "1911.09678",
    archivePrefix = "arXiv",
    primaryClass = "astro-ph.GA",
    doi = "10.1146/annurev-astro-032620-021835",
    journal = "Ann. Rev. Astron. Astrophys.",
    volume = "58",
    pages = "257--312",
    year = "2020"
}

@article{Rantala:2024crf,
    author = "Rantala, Antti and Naab, Thorsten and Lah{\'{e}}n, Natalia",
    title = "{FROST-CLUSTERS {\textendash} I. Hierarchical star cluster assembly boosts intermediate-mass black hole formation}",
    eprint = "2403.10602",
    archivePrefix = "arXiv",
    primaryClass = "astro-ph.GA",
    doi = "10.1093/mnras/stae1413",
    journal = "Mon. Not. Roy. Astron. Soc.",
    volume = "531",
    number = "3",
    pages = "3770--3799",
    year = "2024"
}

@article{Bertone:2018krk,
    author = "Bertone, Gianfranco and Tait, Tim M. P.",
    title = "{A new era in the search for dark matter}",
    eprint = "1810.01668",
    archivePrefix = "arXiv",
    primaryClass = "astro-ph.CO",
    doi = "10.1038/s41586-018-0542-z",
    journal = "Nature",
    volume = "562",
    number = "7725",
    pages = "51--56",
    year = "2018"
}

@article{Sharma:2026tff,
    author = "Sharma, Abhishek and Tahelyani, Divya and Sengupta, Anand S. and Mitra, Sanjit",
    title = "{Probing compact binary coalescences in the decihertz GW band with IndIGO-D}",
    eprint = "2601.06956",
    archivePrefix = "arXiv",
    primaryClass = "gr-qc",
    doi = "10.1103/ccwt-lhj9",
    journal = "Phys. Rev. D",
    volume = "114",
    number = "10",
    pages = "104026",
    year = "2026"
}

@article{Ferreira:2020fam,
    author = "Ferreira, Elisa G. M.",
    title = "{Ultra-light dark matter}",
    eprint = "2005.03254",
    archivePrefix = "arXiv",
    primaryClass = "astro-ph.CO",
    doi = "10.1007/s00159-021-00135-6",
    journal = "Astron. Astrophys. Rev.",
    volume = "29",
    number = "1",
    pages = "7",
    year = "2021"
}

@article{paiella2025seedssuccessgrowingheavy,
    author = "Paiella, Lavinia and Arca Sedda, Manuel and Mestichelli, Benedetta and Ugolini, Cristiano",
    title = "{Seeds to success: growing heavy black holes in dense star clusters}",
    eprint = "2511.00200",
    archivePrefix = "arXiv",
    primaryClass = "astro-ph.GA",
    doi = "10.1051/0004-6361/202557230",
    journal = "Astron. Astrophys.",
    volume = "708",
    pages = "A200",
    url = "https://arxiv.org/abs/2511.00200",
    year = "2026"
}

@article{Phinney:2001di,
    author = "Phinney, E. S.",
    title = "{A Practical theorem on gravitational wave backgrounds}",
    eprint = "astro-ph/0108028",
    archivePrefix = "arXiv",
    month = "7",
    year = "2001",
    journal = ""
}

@article{Ma2019SelfconsistentPC,
    author = "Ma, Xiangcheng and Grudi{\'{c}}, Michael Y. and Quataert, Eliot and Hopkins, Philip F. and Faucher-Gigu{\`{e}}re, Claude-Andr{\'{e}} and Boylan-Kolchin, Michael and Wetzel, Andrew and Kim, Ji-hoon and Murray, Norman and Kere{\v{s}}, Du{\v{s}}an",
    title = "{Self-consistent proto-globular cluster formation in cosmological simulations of high-redshift galaxies}",
    eprint = "1906.11261",
    archivePrefix = "arXiv",
    primaryClass = "astro-ph.GA",
    doi = "10.1093/mnras/staa527",
    journal = "Mon. Not. Roy. Astron. Soc.",
    volume = "493",
    number = "3",
    pages = "4315--4332",
    year = "2020"
}

@article{Planck2018,
    author = "{Planck Collaboration}",
    title = "{Planck 2018 results. VI. Cosmological parameters}",
    eprint = "1807.06209",
    archivePrefix = "arXiv",
    primaryClass = "astro-ph.CO",
    doi = "10.1051/0004-6361/201833910",
    journal = "Astron. Astrophys.",
    volume = "641",
    pages = "A6",
    year = "2020"
}

@article{BritoEtAl2017PRL,
    author = "Brito, Richard and Ghosh, Shrobana and Barausse, Enrico and Berti, Emanuele and Cardoso, Vitor and Dvorkin, Irina and Klein, Antoine and Pani, Paolo",
    title = "{Stochastic and Resolvable Gravitational Waves from Ultralight Bosons}",
    eprint = "1706.05097",
    archivePrefix = "arXiv",
    primaryClass = "gr-qc",
    doi = "10.1103/PhysRevLett.119.131101",
    journal = "Phys. Rev. Lett.",
    volume = "119",
    pages = "131101",
    year = "2017"
}

@article{TsukadaEtAl2019,
    author = "Tsukada, Leo and Callister, Thomas and Matas, Andrew and Meyers, Patrick",
    title = "{First search for a stochastic gravitational-wave background from ultralight bosons}",
    eprint = "1812.09622",
    archivePrefix = "arXiv",
    primaryClass = "astro-ph.HE",
    doi = "10.1103/PhysRevD.99.103015",
    journal = "Phys. Rev. D",
    volume = "99",
    pages = "103015",
    year = "2019"
}

@article{PalombaEtAl2019,
    author = "Palomba, Cristiano and others",
    title = "{Direct Constraints on Ultra-Light Boson Mass from Searches for Continuous Gravitational Waves}",
    eprint = "1909.08854",
    archivePrefix = "arXiv",
    primaryClass = "astro-ph.HE",
    doi = "10.1103/PhysRevLett.123.171101",
    journal = "Phys. Rev. Lett.",
    volume = "123",
    pages = "171101",
    year = "2019"
}

@article{SunBritoIsi2020,
    author = "Sun, Ling and Brito, Richard and Isi, Maximiliano",
    title = "{Search for ultralight bosons in Cygnus X-1 with Advanced LIGO}",
    eprint = "1909.11267",
    archivePrefix = "arXiv",
    primaryClass = "gr-qc",
    doi = "10.1103/PhysRevD.101.063020",
    journal = "Phys. Rev. D",
    volume = "101",
    pages = "063020",
    year = "2020"
}

@article{Cheng:2026dsq,
    author = "Cheng, Yu and Caputo, Andrea and Tomaselli, Giovanni Maria and Witte, Samuel J.",
    title = "{Stars Can Quench Superradiance Around Supermassive Black Holes}",
    eprint = "2610.40895",
    archivePrefix = "arXiv",
    primaryClass = "hep-ph",
    reportNumber = "DESY-26-146, CERN-TH-2026-274",
    month = "10",
    year = "2026",
    journal =""
}

@article{Boskovic:2026boh,
    author = "Bo{\v{s}}kovi{\'{c}}, Mateja and Gathercole, Lucas and Spieksma, Thomas F. M. and Witte, Samuel J.",
    title = "{Self-gravity depletes superradiant clouds}",
    eprint = "2611.26541",
    archivePrefix = "arXiv",
    primaryClass = "hep-ph",
    reportNumber = "DESY-26-165",
    month = "11",
    year = "2026",
    journal =""
}

@article{Foster:2026nuz,
    author = "Foster, Joshua W. and Rodd, Nicholas L.",
    title = "{Black Hole Superradiance and the Gravitational Auger Effect}",
    eprint = "2611.18833",
    archivePrefix = "arXiv",
    primaryClass = "hep-ph",
    month = "11",
    year = "2026",
    journal =""
}

@article{LIGOScientific:2026hex,
    author = "Abac, A. G. and others",
    collaboration = "LIGO Scientific, Virgo, KAGRA",
    title = "{Constraints on ultralight bosons from merging binary and remnant black holes observed during the second and third parts of the fourth LIGO-Virgo-KAGRA observing run}",
    eprint = "2608.11620",
    archivePrefix = "arXiv",
    primaryClass = "gr-qc",
    reportNumber = "LIGO-P2600218",
    doi = "10.1103/dgjv-chmt",
    journal = "Phys. Rev. D",
    volume = "114",
    number = "10",
    pages = "103025",
    year = "2026"
}

@article{Ning:2026ebu,
    author = "Ning, Orion and Safdi, Benjamin R. and Welch, Catherine",
    title = "{No Evidence for Superradiant Axions in LIGO-Virgo-KAGRA GWTC-5 Binary Black Hole Spins}",
    eprint = "2607.01317",
    archivePrefix = "arXiv",
    primaryClass = "hep-ph",
    month = "7",
    year = "2026",
    journal =""
}

@article{LVK2022BosonClouds,
    author = "{LIGO Scientific Collaboration} and {Virgo Collaboration} and {KAGRA Collaboration}",
    title = "{All-sky search for gravitational wave emission from scalar boson clouds around spinning black holes in LIGO O3 data}",
    eprint = "2111.15507",
    archivePrefix = "arXiv",
    primaryClass = "astro-ph.HE",
    doi = "10.1103/PhysRevD.105.102001",
    journal = "Phys. Rev. D",
    volume = "105",
    pages = "102001",
    year = "2022"
}

@article{YuanJiangHuang2022,
    author = "Yuan, Chen and Jiang, Yang and Huang, Qing-Guo",
    title = "{Constraints on an ultralight scalar boson from Advanced LIGO and Advanced Virgo's first three observing runs using the stochastic gravitational-wave background}",
    eprint = "2204.03482",
    archivePrefix = "arXiv",
    primaryClass = "astro-ph.CO",
    doi = "10.1103/PhysRevD.106.023020",
    journal = "Phys. Rev. D",
    volume = "106",
    pages = "023020",
    year = "2022"
}

@article{NgEtAl2021,
    author = "Ng, Ken K. Y. and Vitale, Salvatore and Hannuksela, Otto A. and Li, Tjonnie G. F.",
    title = "{Constraints on Ultralight Scalar Bosons within Black Hole Spin Measurements from LIGO--Virgo's GWTC-2}",
    eprint = "2011.06010",
    archivePrefix = "arXiv",
    primaryClass = "gr-qc",
    doi = "10.1103/PhysRevLett.126.151102",
    journal = "Phys. Rev. Lett.",
    volume = "126",
    pages = "151102",
    year = "2021"
}

@article{CardosoEtAl2018,
    author = "Cardoso, Vitor and Dias, Oscar J. C. and Hartnett, Gavin S. and Middleton, Matthew and Pani, Paolo and Santos, Jorge E.",
    title = "{Constraining the mass of dark photons and axion-like particles through black-hole superradiance}",
    eprint = "1801.01420",
    archivePrefix = "arXiv",
    primaryClass = "gr-qc",
    doi = "10.1088/1475-7516/2018/03/043",
    journal = "JCAP",
    volume = "03",
    pages = "043",
    year = "2018"
}

@article{StottMarsh2018,
    author = "Stott, Matthew J. and Marsh, David J. E.",
    title = "{Black hole spin constraints on the mass spectrum and number of axionlike fields}",
    eprint = "1805.02016",
    archivePrefix = "arXiv",
    primaryClass = "hep-ph",
    doi = "10.1103/PhysRevD.98.083006",
    journal = "Phys. Rev. D",
    volume = "98",
    pages = "083006",
    year = "2018"
}

@article{HoofEtAl2025,
    author = "Hoof, Sebastian and Marsh, David J. E. and Sisk-Reyn{\'{e}}s, J{\'{u}}lia and Matthews, James H. and Reynolds, Christopher S.",
    title = "{Getting more out of black hole superradiance: a statistically rigorous approach to ultralight boson constraints from black hole spin measurements}",
    eprint = "2406.10337",
    archivePrefix = "arXiv",
    primaryClass = "hep-ph",
    doi = "10.1093/mnras/staf1564",
    journal = "Mon. Not. Roy. Astron. Soc.",
    volume = "546",
    number = "2",
    pages = "staf1564",
    year = "2026"
}

@misc{GiannakoudiEtAl2026,
    author = "Giannakoudi, Ifigeneia and Corman, Maxence and East, William E.",
    title = "{Probing ultralight bosons with LISA observations of spinning black hole mergers and follow-up searches of merger remnants}",
    eprint = "2608.09811",
    archivePrefix = "arXiv",
    primaryClass = "gr-qc",
    year = "2026"
}

@article{Haberle2025Distance,
    author = "H{\"{a}}berle, Maximilian and Neumayer, N. and Clontz, C. and Seth, A. C. and Smith, P. J. and Kamann, S. and Pechetti, R. and Nitschai, M. S. and Alfaro-Cuello, M. and Baumgardt, H. and Bellini, A. and Feldmeier-Krause, A. and Kacharov, N. and Libralato, M. and Milone, A. P. and Souza, S. O. and van de Ven, G. and Wang, Z.",
    title = "{oMEGACat. VI. Analysis of the Overall Kinematics of Omega Centauri in 3D: Velocity Dispersion, Kinematic Distance, Anisotropy, and Energy Equipartition}",
    eprint = "2503.04903",
    archivePrefix = "arXiv",
    primaryClass = "astro-ph.GA",
    doi = "10.3847/1538-4357/adbe67",
    journal = "Astrophys. J.",
    volume = "983",
    number = "2",
    pages = "95",
    year = "2025"
}

@article{Haberle2024,
    author = "H{\"{a}}berle, Maximilian and Neumayer, Nadine and Seth, Anil and Bellini, Andrea and Libralato, Mattia and Baumgardt, Holger and Whitaker, Matthew and Dumont, Antoine and Alfaro-Cuello, Mayte and Anderson, Jay and Clontz, Callie and Kacharov, Nikolay and Kamann, Sebastian and Feldmeier-Krause, Anja and Milone, Antonino and Nitschai, Maria Selina and Pechetti, Renuka and van de Ven, Glenn",
    title = "{Fast-moving stars around an intermediate-mass black hole in $\omega$ Centauri}",
    eprint = "2405.06015",
    archivePrefix = "arXiv",
    primaryClass = "astro-ph.GA",
    doi = "10.1038/s41586-024-07511-z",
    journal = "Nature",
    volume = "631",
    number = "8020",
    pages = "285--288",
    year = "2024"
}

@misc{LVKNoise:T2200043v3,
    author = "Coughlin, Michael and others",
    title = "{Noise Curves for use in simulations pre-O4}",
    howpublished = "{LIGO Document T2200043-v3}",
    url = "https://dcc.ligo.org/T2200043-v3/public",
    year = "2022"
}

@article{Allen:1997ad,
    author = "Allen, Bruce and Romano, Joseph D.",
    title = "{Detecting a stochastic background of gravitational radiation: Signal processing strategies and sensitivities}",
    eprint = "gr-qc/9710117",
    archivePrefix = "arXiv",
    doi = "10.1103/PhysRevD.59.102001",
    journal = "Phys. Rev. D",
    volume = "59",
    pages = "102001",
    year = "1999"
}

@article{Siemonsen:2019ebd,
    author = "Siemonsen, Nils and East, William E.",
    title = "{Gravitational wave signatures of ultralight vector bosons from black hole superradiance}",
    eprint = "1910.09476",
    archivePrefix = "arXiv",
    primaryClass = "gr-qc",
    doi = "10.1103/PhysRevD.101.024019",
    journal = "Phys. Rev. D",
    volume = "101",
    number = "2",
    pages = "024019",
    year = "2020"
}

@article{Ellis:2026gwt,
    author = "Ellis, Sebastian A. R. and Ning, Orion and Rodd, Nicholas L. and Sch{\"{u}}tte-Engel, Jan",
    title = "{Crowdsourcing gravitational waves from superradiant axions}",
    eprint = "2603.15734",
    archivePrefix = "arXiv",
    primaryClass = "hep-ph",
    reportNumber = "RIKEN-iTHEMS-Report-26",
    doi = "10.1103/ddc7-2pch",
    journal = "Phys. Rev. D",
    volume = "114",
    number = "7",
    pages = "075027",
    year = "2026"
}

@article{Banares-Hernandez:2015kft,
    author = "Ba{\~{n}}ares-Hern{\'{a}}ndez, Andr{\'{e}}s and Calore, Francesca and Martin Camalich, Jorge and Read, Justin I.",
    title = "{New constraints on the central mass contents of Omega Centauri from combined stellar kinematics and pulsar timing}",
    eprint = "2408.00939",
    archivePrefix = "arXiv",
    primaryClass = "astro-ph.GA",
    reportNumber = "CERN-TH-2024-131",
    doi = "10.1051/0004-6361/202451763",
    journal = "Astron. Astrophys.",
    volume = "693",
    pages = "A104",
    year = "2025"
}

@article{Badurina:2022ngn,
    author = "Badurina, Leonardo and Gibson, Valerie and McCabe, Christopher and Mitchell, Jeremiah",
    title = "{Ultralight dark matter searches at the sub-Hz frontier with atom multigradiometry}",
    eprint = "2211.01854",
    archivePrefix = "arXiv",
    primaryClass = "hep-ph",
    reportNumber = "KCL-PH-TH/2022-29, AION-REPORT/2022-3",
    doi = "10.1103/PhysRevD.107.055002",
    journal = "Phys. Rev. D",
    volume = "107",
    number = "5",
    pages = "055002",
    year = "2023"
}

@article{Arduini:2026vxb,
    author = "Arduini, Gianluigi and others",
    title = "{Technical Proposal for the Atom Interferometer CERN Experiment (AICE) Facility}",
    eprint = "2608.18743",
    archivePrefix = "arXiv",
    primaryClass = "hep-ex",
    reportNumber = "CERN-PBC-REPORT-2026-001",
    month = "8",
    year = "2026",
    journal =""
}

@article{LargeScaleAI2023,
    author = "Buchmueller, Oliver and Ellis, John and Schneider, Ulrich",
    title = "{Large-Scale Atom Interferometry for Fundamental Physics}",
    eprint = "2306.17726",
    archivePrefix = "arXiv",
    primaryClass = "astro-ph.CO",
    doi = "10.1080/00107514.2023.2239008",
    journal = "Contemp. Phys.",
    volume = "64",
    number = "2",
    pages = "93--110",
    year = "2023"
}

@article{Arvanitaki:2016qwi,
    author = "Arvanitaki, Asimina and Baryakhtar, Masha and Dimopoulos, Savas and Dubovsky, Sergei and Lasenby, Robert",
    title = "{Black Hole Mergers and the QCD Axion at Advanced LIGO}",
    eprint = "1604.03958",
    archivePrefix = "arXiv",
    primaryClass = "hep-ph",
    doi = "10.1103/PhysRevD.95.043001",
    journal = "Phys. Rev. D",
    volume = "95",
    number = "4",
    pages = "043001",
    year = "2017"
}

@article{Isi:2018pzk,
    author = "Isi, Maximiliano and Sun, Ling and Brito, Richard and Melatos, Andrew",
    title = "{Directed searches for gravitational waves from ultralight bosons}",
    eprint = "1810.03812",
    archivePrefix = "arXiv",
    primaryClass = "gr-qc",
    reportNumber = "LIGO-P1800270",
    doi = "10.1103/PhysRevD.99.084042",
    journal = "Phys. Rev. D",
    volume = "99",
    number = "8",
    pages = "084042",
    year = "2019",
    note = "[Erratum: Phys.Rev.D 102, 049901 (2020)]"
}

@article{Babak:2017tow,
    author = "Babak, Stanislav and Gair, Jonathan and Sesana, Alberto and Barausse, Enrico and Sopuerta, Carlos F. and Berry, Christopher P. L. and Berti, Emanuele and Amaro-Seoane, Pau and Petiteau, Antoine and Klein, Antoine",
    title = "{Science with the space-based interferometer LISA. V: Extreme mass-ratio inspirals}",
    eprint = "1703.09722",
    archivePrefix = "arXiv",
    primaryClass = "gr-qc",
    doi = "10.1103/PhysRevD.95.103012",
    journal = "Phys. Rev. D",
    volume = "95",
    number = "10",
    pages = "103012",
    year = "2017"
}

@article{Tsukada:2020lgt,
    author = "Tsukada, Leo and Brito, Richard and East, William E. and Siemonsen, Nils",
    title = "{Modeling and searching for a stochastic gravitational-wave background from ultralight vector bosons}",
    eprint = "2011.06995",
    archivePrefix = "arXiv",
    primaryClass = "astro-ph.HE",
    doi = "10.1103/PhysRevD.103.083005",
    journal = "Phys. Rev. D",
    volume = "103",
    number = "8",
    pages = "083005",
    year = "2021"
}

@article{AEDGE:2019nxb,
    author = "El-Neaj, Yousef Abou and others",
    collaboration = "AEDGE",
    title = "{AEDGE: Atomic Experiment for Dark Matter and Gravity Exploration in Space}",
    eprint = "1908.00802",
    archivePrefix = "arXiv",
    primaryClass = "gr-qc",
    reportNumber = "KCL-PH-TH/2019-65, CERN-TH-2019-126",
    doi = "10.1140/epjqt/s40507-020-0080-0",
    journal = "EPJ Quant. Technol.",
    volume = "7",
    pages = "6",
    year = "2020"
}

@article{Kruijssen2012OnTF,
    author = "Kruijssen, J. M. Diederik",
    title = "{On the fraction of star formation occurring in bound stellar clusters}",
    eprint = "1208.2963",
    archivePrefix = "arXiv",
    primaryClass = "astro-ph.CO",
    doi = "10.1111/j.1365-2966.2012.21923.x",
    journal = "Mon. Not. Roy. Astron. Soc.",
    volume = "426",
    pages = "3008--3040",
    year = "2012"
}

@article{Bernadich:2026kdk,
    author = "Colom i Bernadich, Miquel and others",
    title = "{The pulsar population of Omega Centauri: New TRAPUM searches, timing, and cluster dynamics with MeerKAT and Parkes}",
    eprint = "2603.21845",
    archivePrefix = "arXiv",
    primaryClass = "astro-ph.HE",
    doi = "10.1051/0004-6361/202659916",
    journal = "Astron. Astrophys.",
    volume = "715",
    pages = "A312",
    year = "2026"
}

@article{Ferrone2023TheEP,
    author = "Ferrone, Salvatore and Di Matteo, Paola and Mastrobuono-Battisti, Alessandra and Haywood, Misha and Snaith, Owain N. and Montuori, Marco and Khoperskov, Sergey and Valls-Gabaud, David",
    title = "{The e-TidalGCs project. Modeling the extra-tidal features generated by Galactic globular clusters}",
    eprint = "2301.05166",
    archivePrefix = "arXiv",
    primaryClass = "astro-ph.GA",
    doi = "10.1051/0004-6361/202244141",
    journal = "Astron. Astrophys.",
    volume = "673",
    pages = "A44",
    year = "2023"
}

@article{Barausse:2012fy,
    author = "Barausse, Enrico",
    title = "{The evolution of massive black holes and their spins in their galactic hosts}",
    eprint = "1201.5888",
    archivePrefix = "arXiv",
    primaryClass = "astro-ph.CO",
    doi = "10.1111/j.1365-2966.2012.21057.x",
    journal = "Mon. Not. Roy. Astron. Soc.",
    volume = "423",
    pages = "2533--2557",
    year = "2012"
}

@article{Burke:2024wcf,
    author = "Burke, Colin J. and Natarajan, Priyamvada and Baldassare, Vivienne F. and Geha, Marla",
    title = "{Multiwavelength Constraints on the Local Black Hole Occupation Fraction}",
    eprint = "2410.11177",
    archivePrefix = "arXiv",
    primaryClass = "astro-ph.GA",
    doi = "10.3847/1538-4357/ad94d9",
    journal = "Astrophys. J.",
    volume = "978",
    number = "1",
    pages = "77",
    year = "2025"
}

@article{Robson:2018ifk,
    author = "Robson, Travis and Cornish, Neil J. and Liu, Chang",
    title = "{The construction and use of LISA sensitivity curves}",
    eprint = "1803.01944",
    archivePrefix = "arXiv",
    primaryClass = "astro-ph.HE",
    doi = "10.1088/1361-6382/ab1101",
    journal = "Class. Quant. Grav.",
    volume = "36",
    number = "10",
    pages = "105011",
    year = "2019"
}

@article{matteucci2021modelling,
    author = "Matteucci, Francesca",
    title = "{Modelling the chemical evolution of the Milky Way}",
    eprint = "2106.13145",
    archivePrefix = "arXiv",
    primaryClass = "astro-ph.GA",
    doi = "10.1007/s00159-021-00133-8",
    journal = "Astron. Astrophys. Rev.",
    volume = "29",
    number = "1",
    pages = "5",
    publisher = "Springer",
    year = "2021"
}

@article{Freitag:2005yd,
    author = "Freitag, Marc and G{\"{u}}rkan, M. Atakan and Rasio, Frederic A.",
    title = "{Runaway collisions in young star clusters -- II. Numerical results}",
    eprint = "astro-ph/0503130",
    archivePrefix = "arXiv",
    doi = "10.1111/j.1365-2966.2006.10096.x",
    journal = "Mon. Not. Roy. Astron. Soc.",
    volume = "368",
    pages = "141--161",
    year = "2006"
}

@article{Wen:2021yhz,
    author = "Wen, Sixiang and Jonker, Peter G. and Stone, Nicholas C. and Zabludoff, Ann I.",
    title = "{Mass, Spin, and Ultralight Boson Constraints from the Intermediate-mass Black Hole in the Tidal Disruption Event 3XMM J215022.4{\textendash}055108}",
    eprint = "2104.01498",
    archivePrefix = "arXiv",
    primaryClass = "astro-ph.HE",
    doi = "10.3847/1538-4357/ac00b5",
    journal = "Astrophys. J.",
    volume = "918",
    number = "2",
    pages = "46",
    year = "2021"
}

@article{LIGOScientific:2016wof,
    author = "Abbott, Benjamin P and others",
    collaboration = "LIGO Scientific",
    title = "{Exploring the Sensitivity of Next Generation Gravitational Wave Detectors}",
    eprint = "1607.08697",
    archivePrefix = "arXiv",
    primaryClass = "astro-ph.IM",
    reportNumber = "LIGO-P1600143",
    doi = "10.1088/1361-6382/aa51f4",
    journal = "Class. Quant. Grav.",
    volume = "34",
    number = "4",
    pages = "044001",
    year = "2017"
}

@article{Hild:2010id,
    author = "Hild, Stefan and others",
    title = "{Sensitivity Studies for Third-Generation Gravitational Wave Observatories}",
    eprint = "1012.0908",
    archivePrefix = "arXiv",
    primaryClass = "gr-qc",
    doi = "10.1088/0264-9381/28/9/094013",
    journal = "Class. Quant. Grav.",
    volume = "28",
    pages = "094013",
    year = "2011"
}

@article{Aggarwal:2025noe,
    author = "Aggarwal, Nancy and others",
    title = "{Challenges and opportunities of gravitational-wave searches above 10 kHz}",
    eprint = "2501.11723",
    archivePrefix = "arXiv",
    primaryClass = "gr-qc",
    reportNumber = "CERN-TH-2025-014, DESY-25-007",
    doi = "10.1007/s41114-025-00060-5",
    journal = "Living Rev. Rel.",
    volume = "28",
    number = "1",
    pages = "10",
    year = "2025"
}

@article{Branchesi:2023mws,
    author = "Branchesi, Marica and others",
    title = "{Science with the Einstein Telescope: a comparison of different designs}",
    eprint = "2303.15923",
    archivePrefix = "arXiv",
    primaryClass = "gr-qc",
    reportNumber = "ET-0084A-23",
    doi = "10.1088/1475-7516/2023/07/068",
    journal = "JCAP",
    volume = "07",
    pages = "068",
    year = "2023"
}

@article{Baldry:2011fj,
    author = "Baldry, I. K. and others",
    title = "{Galaxy And Mass Assembly (GAMA): The galaxy stellar mass function at z {\ensuremath{<}} 0.06}",
    eprint = "1111.5707",
    archivePrefix = "arXiv",
    primaryClass = "astro-ph.CO",
    doi = "10.1111/j.1365-2966.2012.20340.x",
    journal = "Mon. Not. Roy. Astron. Soc.",
    volume = "421",
    pages = "621--634",
    year = "2012"
}

@article{Caputo:2026rle,
    author = "Caputo, Andrea and Domcke, Valerie",
    title = "{From S2 to LISA: Astrometric Bounds on Extreme-Mass-Ratio Inspirals and Bursts}",
    eprint = "2607.26127",
    archivePrefix = "arXiv",
    primaryClass = "astro-ph.GA",
    reportNumber = "CERN-TH-2026-176",
    doi = "10.1103/765k-wwwc",
    journal = "Phys. Rev. D",
    year = "2026",
    note = "Accepted for publication"
}

@article{Rantala2026,
    author = "Rantala, Antti and Naab, Thorsten and Lah{\'{e}}n, Natalia and Reuter, Klaus and Rampp, Markus and Chru{\'{s}}li{\'{n}}ska, Martyna and Reinoso, Basti{\'{a}}n",
    title = "{FROST-CLUSTERS -- III. Metallicity-dependent intermediate-mass black hole formation by runaway collisions in dense star clusters}",
    eprint = "2601.07917",
    archivePrefix = "arXiv",
    primaryClass = "astro-ph.GA",
    doi = "10.1093/mnras/stag986",
    journal = "Mon. Not. Roy. Astron. Soc.",
    volume = "549",
    number = "4",
    pages = "stag986",
    url = "https://arxiv.org/abs/2601.07917",
    year = "2026"
}

@article{Sedda:2019uro,
    author = "Arca Sedda, Manuel and others",
    title = "{The Missing Link in Gravitational-Wave Astronomy: Discoveries waiting in the decihertz range}",
    eprint = "1908.11375",
    archivePrefix = "arXiv",
    primaryClass = "gr-qc",
    doi = "10.1088/1361-6382/abb5c1",
    journal = "Class. Quant. Grav.",
    volume = "37",
    number = "21",
    pages = "215011",
    year = "2020"
}

\end{document}